\documentclass[prl,longbibliography,aps,reprint,showpacs,raggedbottom,nofootinbib,superscriptaddress,floatfix]{revtex4-2}

\usepackage{graphicx}
\usepackage{dcolumn}
\usepackage{bm}
\usepackage{hyperref}
\usepackage{gensymb}
\usepackage{siunitx}
\usepackage{amsmath}
\usepackage{amsfonts}
\usepackage{xcolor}
\usepackage{array,multirow}
\usepackage{xspace}
\usepackage[markup=underlined]{changes}

\newcommand{\ignore}[1]{}
\newcommand{\CuO}{Cu$_2$O\xspace}

\begin{document}

\title{Imaging interaction-induced momentum transfer of frozen Rydberg excitons}

\author{Poulab Chakrabarti}
\email{chakrabarti@insa-toulouse.fr}
\affiliation{Univ Toulouse, INSA Toulouse, CNRS, LPCNO, Toulouse, France}
\author{Kerwan Morin}
\affiliation{Univ Toulouse, INSA Toulouse, CNRS, LPCNO, Toulouse, France}
\author{Shiva Kant Tiwari}
\affiliation{Department of Chemistry, Purdue University, West Lafayette, Indiana 47907, USA}
\author{Hiram E. Díaz Berríos}
\affiliation{Elmore Family School of Electrical and Computer Engineering, Purdue University, West Lafayette, Indiana 47907, USA}
\author{Maxime Mauguet}
\affiliation{Univ Toulouse, INSA Toulouse, CNRS, LPCNO, Toulouse, France}
\author{Delphine Lagarde}
\affiliation{Univ Toulouse, INSA Toulouse, CNRS, LPCNO, Toulouse, France}
\author{Xavier Marie}
\affiliation{Univ Toulouse, INSA Toulouse, CNRS, LPCNO, Toulouse, France}
\affiliation{Institut Universitaire de France, Paris, France}
\author{Valentin Walther}
\affiliation{Department of Chemistry, Purdue University, West Lafayette, Indiana 47907, USA}
\affiliation{Department of Physics and Astronomy, Purdue University, West Lafayette, Indiana 47907, USA}
\author{Thomas Boulier}
\email{boulier@insa-toulouse.fr}
\affiliation{Univ Toulouse, INSA Toulouse, CNRS, LPCNO, Toulouse, France}

\date{\today}

\begin{abstract}
The momentum exchanged between colliding particles is the most direct signature of their interaction. For quasiparticles in solids, it is rarely accessible, especially when they live too briefly to move and be detected. Rydberg excitons in cuprous oxide (\CuO) are unusual in this respect, as they interact strongly over long distances, yet form an effectively frozen gas whose interactions are mostly known from spectra. Here we show that the light they emit converts momentum transfer between excitons into a spatial pattern, in the spirit of a time-of-flight measurement in which only the photons travel. We observe that, after resonant two-photon excitation of states with high principal quantum number $n$, the emission develops wings perpendicular to the light propagation, far from the excitation spot. The wings are absent for low $n$, grow strongly with $n$ and excitation power, and their onset propagates at a sizable fraction of the speed of light in the crystal. They appear only in the delayed emission from real excitons, together with picosecond depolarization, and remain partially coherent with the central emission. A semiclassical model combining weak scattering on fixed defects with dominant Rydberg--Rydberg exciton scattering captures the main spatial trends.

\end{abstract}

\maketitle
The momentum exchanged in a collision is a direct signature of how particles interact. Its measurement lies at the heart of scattering experiments in high-energy physics. In dilute atomic gases, the exchanged momentum can be inferred from the positions of scattered atoms after a known time of flight~\cite{thomas2004imaging}. When direct observation of the particles is impossible, the radiation they emit can instead reveal their dynamics. Astrophysicists have long exploited this principle across cosmic distances, from reconstructing the motion of expanding ejecta~\cite{churazov2014cobalt,milisavljevic2015bubble} to uncovering high-energy particle collisions in supernova remnants~\cite{ackermann2013detection}.

In condensed matter, light emission similarly provides access to the dynamics of otherwise elusive quasiparticles. In semiconductor microcavities, for instance, momentum-resolved emission reveals exciton--polariton scattering~\cite{Tassone1999,Deng2010,Carusotto2013}. In dense exciton ensembles, repulsive interactions can drive a measurable expansion of the exciton cloud~\cite{vogele2009density}. Recently, time- and angle-resolved photoemission spectroscopy (TR-ARPES) has enabled the visualization of excitonic energy--momentum distributions in monolayer semiconductors~\cite{madeo2020directly}. Yet resolving the weak, short-ranged interactions between conventional ground-state excitons at the few-particle level remains exceedingly challenging, even under strong spatial confinement~\cite{delteil2019towards}.

In atomic physics, excitation to Rydberg states has proved a remarkably effective way to enhance interactions. Their strength and long range have enabled the entanglement of atomic qubits~\cite{evered2023parallel} and the realization of photonic quantum gates~\cite{tiarks2019photon}. In ultracold gases, these interactions can drive the dynamics while the atomic positions remain effectively frozen~\cite{anderson1998resonant,mourachko1998many}. The exquisite control achieved over individual atoms has allowed interaction potentials to be mapped as a function of interatomic separation~\cite{beguin2013direct} and even the vibrational structure of Rydberg macrodimers to be resolved~\cite{hollerith2019quantum}.

Rydberg excitons offer a direct solid-state counterpart. Cuprous oxide (\CuO) stands out among semiconductors, hosting a hydrogen-like exciton series extending to principal quantum numbers $n$ as high as 30, far beyond those observed in other materials~\cite{kazimierczuk2014giant,assmann2020semiconductor,versteegh2021giant,heckotter2024rydberg,heckotter2025spectrum}. These excitons share the characteristic scaling laws of Rydberg atoms and reach comparable micron-scale dimensions and blockade radii~\cite{kazimierczuk2014giant,heckotter2017scaling,heckotter2021asymmetric}. Their interactions give rise to pronounced optical nonlinearities at remarkably low excitation intensities~\cite{morin2022self,walther2020plasma} and are expected to redistribute momentum, shaping the relaxation and dephasing processes crucial to the development of coherent Rydberg-exciton quantum technologies~\cite{heckotter2024rydberg,gallagher2022microwave,orfanakis2022rydberg,makhonin2024nonlinear}.

Yet, much of the rich structure predicted for Rydberg-exciton interaction potentials~\cite{walther2018interactions,morawetz2023manybody,panda2025effective} remains experimentally untested. Experimental investigations have relied predominantly on nonlinear optical spectroscopy, revealing energy shifts, broadening and Rydberg blockade~\cite{walther2020plasma,heckotter2021asymmetric,farenbruch2026interaction}, while leaving the underlying momentum dynamics largely unexplored. Under resonant excitation, Rydberg excitons naturally form an effectively frozen gas: the small momentum imparted by the exciting photons, combined with the large exciton mass and short lifetime~\cite{Chakrabarti2025}, precludes conventional time-of-flight measurements.

\begin{figure*}[ht]
  \centering
  \includegraphics[width=1\textwidth]{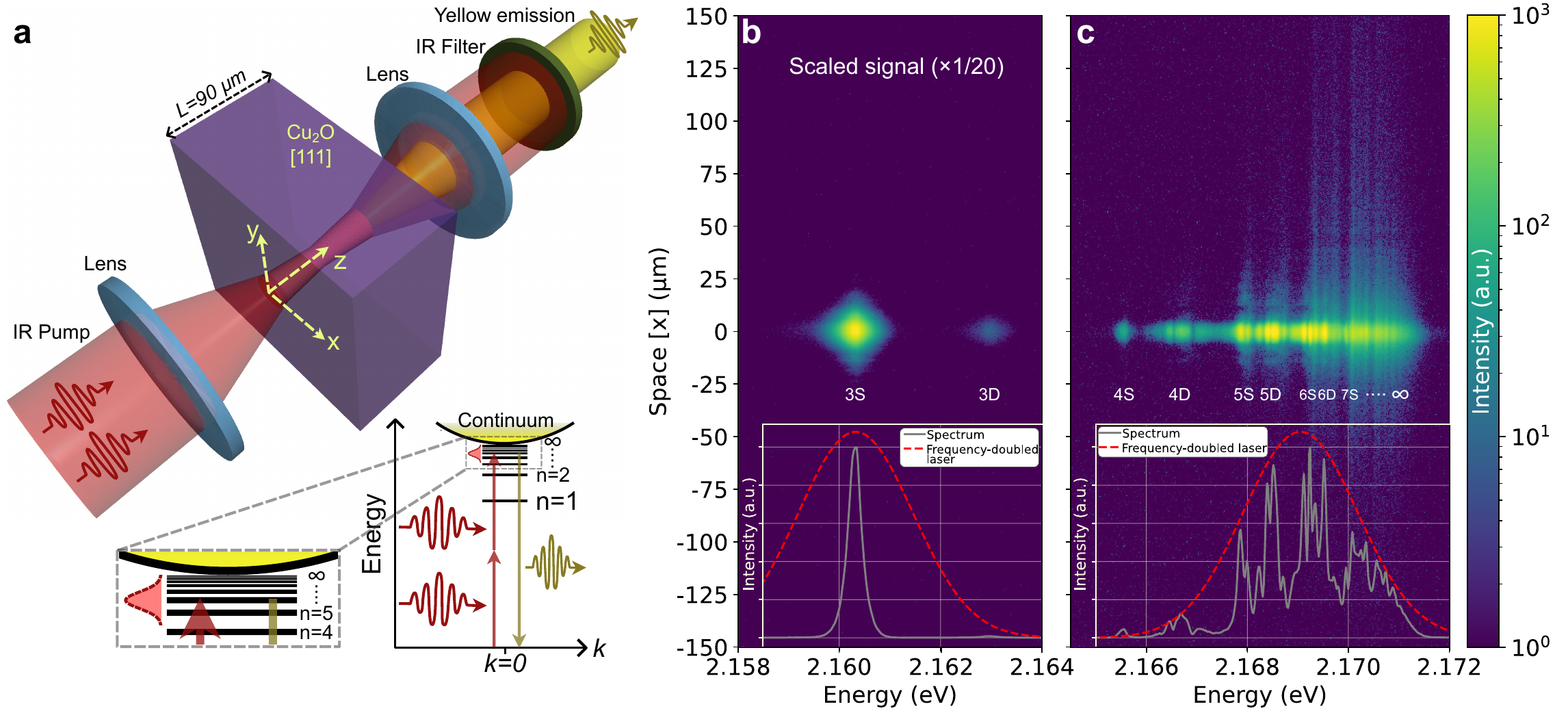}
  \caption{\textbf{Experimental setup and spatially resolved spectroscopy of resonantly excited Rydberg excitons in \CuO.}
\textbf{a}, Schematic of the resonant two-photon infrared excitation and collection of the yellow emission in transmission geometry. The inset illustrates excitation of even-parity Rydberg states and subsequent radiative emission.
\textbf{b}, Energy--space image in the low-\(n\) region, showing the spatially confined $3S$ and $3D$ emission.
\textbf{c}, Energy--space image across the higher Rydberg manifold. Pronounced lateral wings develop for the higher-\(n\) resonances and extend well beyond the excitation region. The insets in \textbf{b} and \textbf{c} show the corresponding spatially integrated spectra together with the doubled laser spectra.}
  \label{fig:fig1}
\end{figure*}

Here we show that the emitted photons can take over the role of the flying particles. In our high-purity \CuO crystals, scattering by defects is sufficiently weak for excitons to retain memory of their initial momentum until radiative decay. Interactions between excitons can therefore redirect their emission, translating momentum exchange into a spatial pattern of light as the photons propagate through the crystal. Under resonant excitation of high-$n$ states, we observe pronounced lateral wings extending far beyond the excitation region. We identify these wings as a signature of Rydberg--Rydberg scattering.

\subsection*{Anomalous emission from Rydberg excitation}

Figure~\ref{fig:fig1} introduces the experimental observation. Even-parity Rydberg states are resonantly excited by two co-propagating infrared photons on one side of the sample, and the yellow emission is imaged at the opposite face (Fig.~\ref{fig:fig1}a, Methods and Supplementary Note~1). Under excitation in the high-\(n\) Rydberg manifold, the emission contains the expected bright component near the excitation axis, together with a weaker anomalous lateral component (``wings'') extending far beyond the excitation region (Fig.~\ref{fig:fig1}c). This extended signal has a non-trivial spatial shape, which motivates a model-independent characterization. Crucially, it is distinctly tied to the Rydberg states. It is stronger for higher principal quantum numbers and absent for above-gap excitation and for low-\(n\) states. The 3S state provides a particularly useful control, since its emission is much brighter but remains spatially localized (Fig.~\ref{fig:fig1}b). The wings are therefore not a generic feature of light emitted inside the crystal, and require the high-$n$ Rydberg regime.

The wings extend over lateral distances several times the crystal thickness. Photons propagating directly from the excitation region to the outer wings would therefore reach the crystal surface at angles well beyond the critical angle for total internal reflection. Their detection requires an additional outcoupling mechanism, potentially provided by surface roughness.

\subsection*{Power dependence}

\begin{figure}[t]
\begin{center}
  \includegraphics[width=1.0\linewidth]{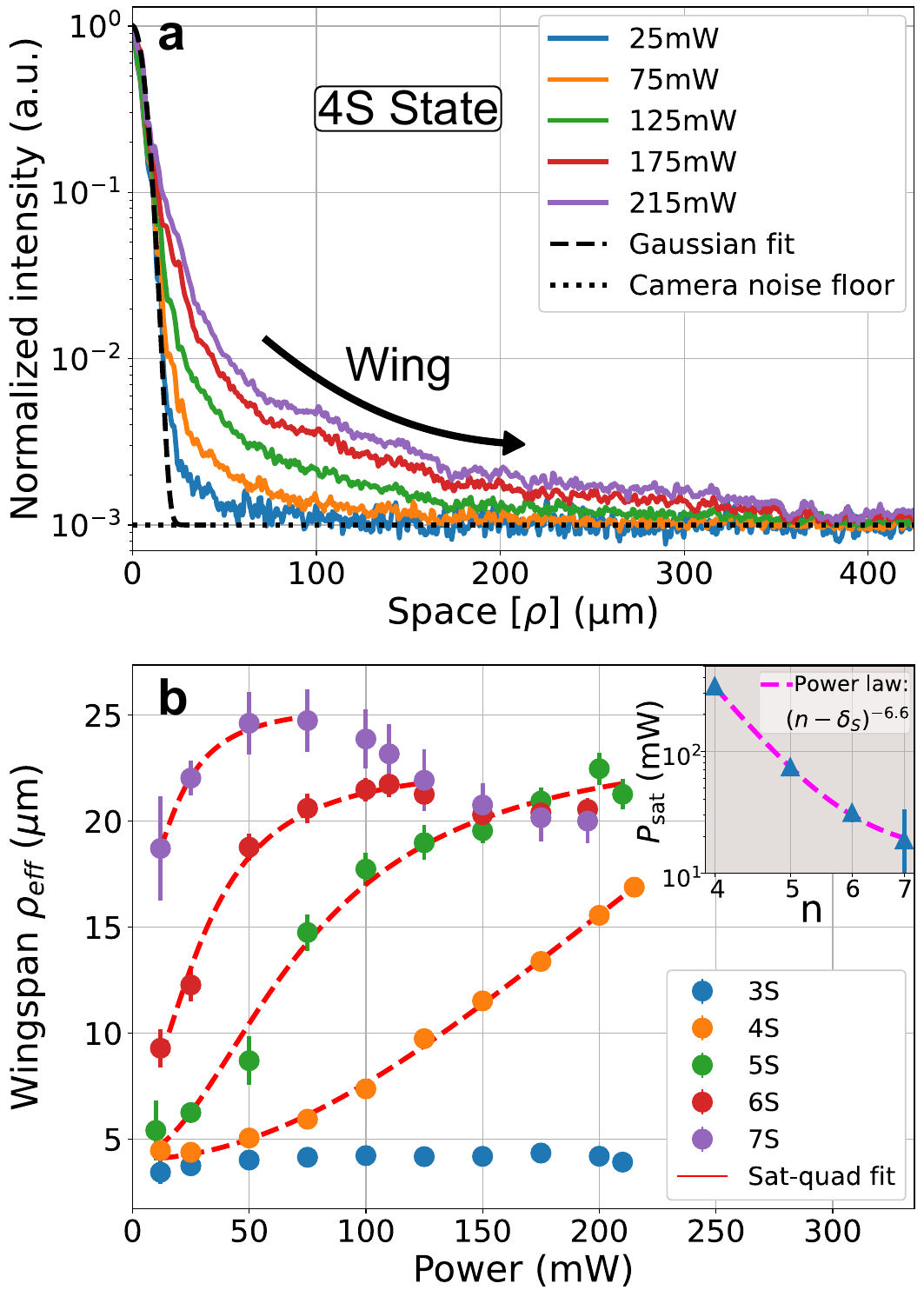}
  \caption{\textbf{Power dependence of the lateral wings.}
\textbf{a}, Spatial profiles of the emission around the $4S$ resonance for increasing excitation power, showing the progressive growth of the wings. Each profile is normalized to show the relative weight of the wing. A Gaussian fit to the central region (black dashes) captures the excitation spot but not the wings. The camera noise floor is indicated (black dots).
\textbf{b}, Wingspan $\rho_{\mathrm{eff}}$ as a function of excitation power for several Rydberg states. Dashed lines are phenomenological saturating quadratic fits. Error bars combine the uncertainties from the noise-floor subtraction and from the choice of integration window (Supplementary Note~2). Inset: saturation power extracted from the fits as a function of principal quantum number, with a power-law guide to the eye.}
  \label{fig:fig2}
  \vspace{-0.5cm}
\end{center}
\end{figure}

Figure~\ref{fig:fig2}a shows representative profiles for the 4S resonance at several excitation powers $P$. For quantitative comparisons, we use the symmetrized line cuts \(I(\rho)\) ($\rho\in [0,\infty]$) and define the model-agnostic wingspan $\rho_{\mathrm{eff}}$ as its first statistical moment (Supplementary Note~2)
\begin{equation}
    \rho_{\mathrm{eff}} = \frac{\displaystyle \int_{0}^{\rho_{\max}} \rho\, I(\rho)\, d\rho}{\displaystyle \int_{0}^{\rho_{\max}} I(\rho)\, d\rho}.
\end{equation}
Increasing $P$ progressively transfers the relative weight from the central spot into the lateral wings, while the signal remains above the camera noise floor over the relevant range.

The extracted $\rho_{\mathrm{eff}}(P)$ is shown in Fig.~\ref{fig:fig2}b for several principal quantum numbers. The 3S state remains essentially power-independent, whereas higher-\(n\) states show a pronounced growth with power. This growth initially becomes steeper as \(n\) increases, but $\rho_{\mathrm{eff}}$ tends to saturate, and even decrease, at high power. The initial increase is approximately quadratic in excitation power, consistent with a density-dependent process seeded by two-photon creation of the Rydberg population~\cite{Mund2018high,farenbruch2026interaction}.

A finite low-power offset is also visible, and this offset itself increases with \(n\). We therefore separate two contributions at the phenomenological level: a weak, nearly power-independent component and a stronger power- and \(n\)-dependent component. The former motivates the fixed-defect scattering channel introduced below~\cite{kruger2020interaction,bergen2023large,morin2024characterization,tiwari2026low}, while the latter points to Rydberg--Rydberg scattering.

Finally, the characteristic saturation power $P_{\mathrm{sat}}$ extracted from phenomenological fits (Supplementary Note~2) decreases rapidly with principal quantum number, approximately as $(n-\delta_S)^{-6.6\pm0.2}$, where $\delta_S$ is the quantum defect of the S series. Although this behavior is reminiscent of Rydberg blockade, $P_{\mathrm{sat}}$ characterizes the saturation of the spatial wingspan, which also depends on the exciton lifetime and scattering rate. The rapid shift towards lower powers at higher $n$ nevertheless reflects the strongly increasing sensitivity of the lateral emission to Rydberg character.

\subsection*{Time-resolved propagation}

\begin{figure}[t]
\begin{center}
  \includegraphics[width=1.0\linewidth]{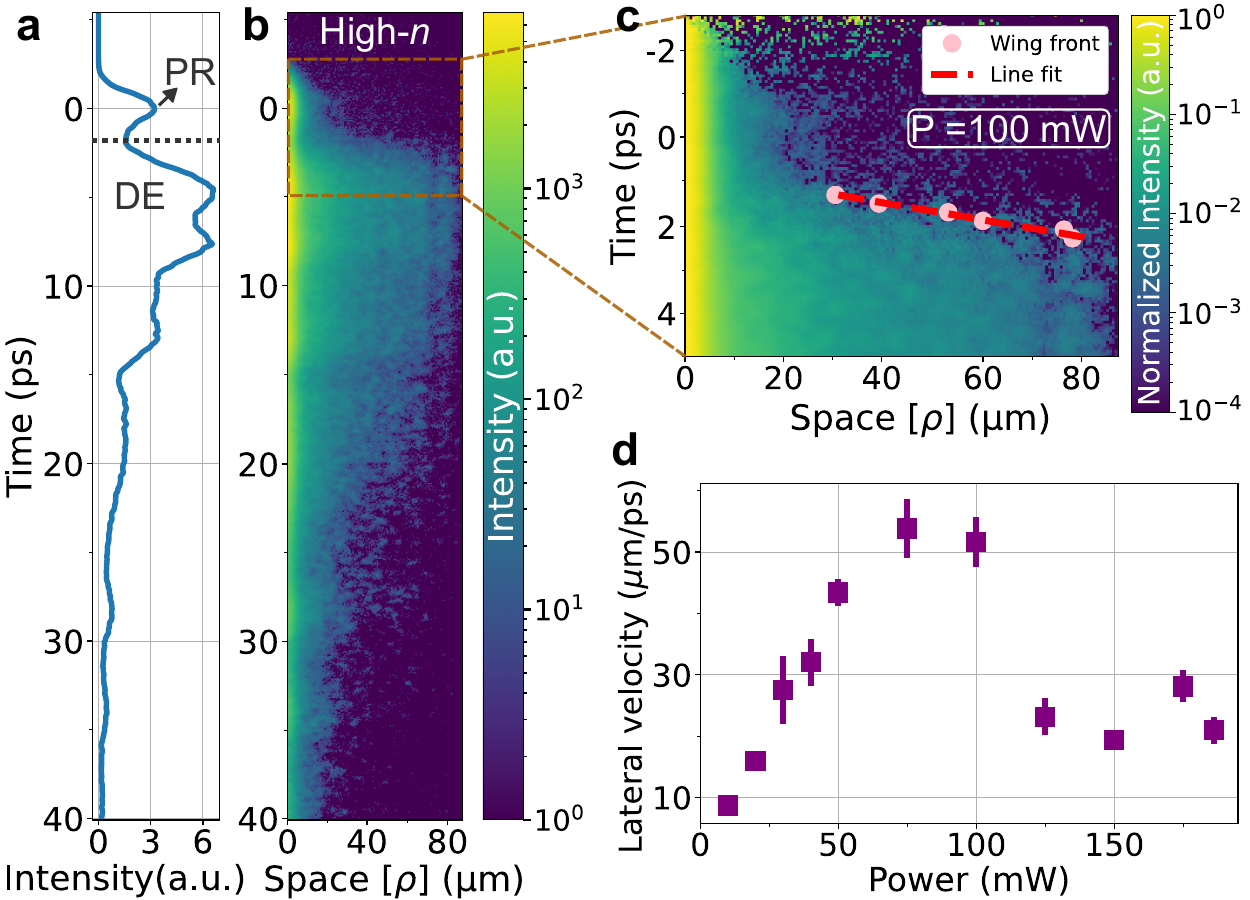}
  \caption{\textbf{Time-resolved propagation of the lateral wings.}
\textbf{a}, Evolution of the central ($\rho=0$) intensity versus time. The first peak is the pulse-synchronous ($\sim1.7~\si{\pico\second}$ pulse width) prompt response (PR) while the later signal is the delayed emission (DE) from the freely evolving excitons~\cite{morin2026emission}. The time origin $t=0$ is set at the maximum of the PR, which marks the arrival of the laser pulse, and is common to panels \textbf{a}--\textbf{c}.
\textbf{b}, Time--space emission map obtained under pulsed excitation centered on the $7S$ resonance. The prompt response remains spatially confined, whereas the slanted lateral onset appears only in the delayed emission. 
\textbf{c}, Enlarged view of the early-time region after normalization at each time delay. Points indicate the automatically extracted wing front and the line is a linear fit, yielding the effective lateral propagation velocity.
\textbf{d}, Extracted lateral velocity as a function of average incident infrared power. Error bars denote the uncertainty of the linear front fit. The velocity increases in the same power range as the time-integrated wingspan, before decreasing at the highest powers.}
  \label{fig:fig3}
  \vspace{-0.5cm}
\end{center}
\end{figure}

\begin{figure}[t]
\begin{center}
  \includegraphics[width=1.0\linewidth]{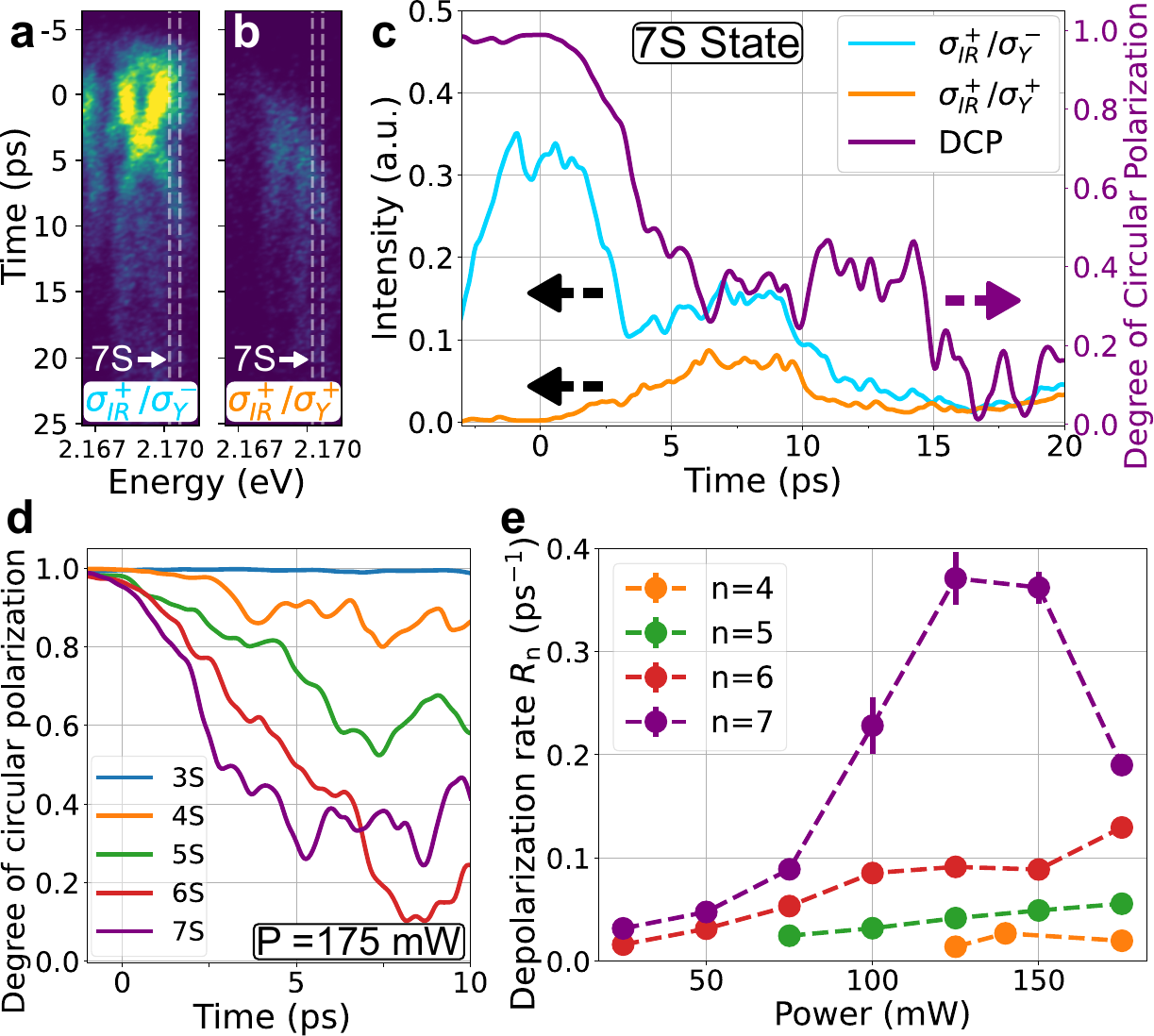}
  \caption{\textbf{Polarization dynamics of the Rydberg emission.}
\textbf{a,b}, Time--energy images measured around the 7S resonance at an average incident infrared power of \(175~\mathrm{mW}\), in the selection-rule-allowed cross-circular channel (\(\sigma^+_{IR}/\sigma^-_Y\)) and the nominally suppressed co-circular channel (\(\sigma^+_{IR}/\sigma^+_Y\)), respectively. The prompt response remains strongly polarization selective, whereas a sizable co-circular contribution develops only in the delayed emission. 
\textbf{c}, Time-dependent intensities of the two circular-polarization channels, spectrally integrated around the $7S$ resonance, together with the corresponding degree of circular polarization (DCP, right axis). %
\textbf{d}, DCP dynamics for the \(3S\)--\(7S\) states at \(175~\mathrm{mW}\), plotted relative to the delayed-emission onset. The 3S emission remains nearly fully circularly polarized, whereas progressively stronger and faster depolarization develops for increasing principal quantum number.
\textbf{e}, Depolarization rate \(R_{\mathrm{n}}\) extracted from exponential fits to the DCP dynamics as a function of excitation power for \(n=4\)--7. Error bars represent the fit uncertainties.}
  \label{fig:fig4}
  \vspace{-0.5cm}
\end{center}
\end{figure}

We follow the onset of the wings using a synchroscan streak camera with sub-picosecond resolution (Methods and Supplementary Notes~1 and~3). A representative time--space map is shown in Fig.~\ref{fig:fig3}. The central emission is on the excitation axis, while the wing signal has a slanted onset in the $(\rho, t)$ plane: larger distances are reached at later delays, indicating a finite speed. A linear fit to the leading edge (Fig.~\ref{fig:fig3}c and Methods) yields an apparent lateral velocity of the order of several tens of micrometres per picosecond, a sizable fraction of the speed of light in \CuO, \(c/n_Y\simeq 98~\mu\mathrm{m/ps}\) for a refractive index \(n_Y\simeq3.05\) at the emission wavelength~\cite{farenbruch2026interaction}. Although this apparent velocity depends on the propagation geometry and does not directly measure the velocity of the signal carrier, it is far too large to be explained by real-space exciton motion in our geometry and instead indicates propagation of emitted photons inside the crystal.

Resonant two-photon excitation produces two temporally distinct responses~\cite{morin2026emission}: a pulse-synchronous broadband prompt response (PR), dominated by the driven nonlinear polarization at the doubled frequency, and a delayed emission (DE) originating from real exciton populations. Here, the timing also identifies which optical channel carries the wings: the prompt response around $t=0$ remains confined to the excitation region, whereas the wing signal develops only in the delayed emission. Since both components are recorded in the same spectral region and through the same optical system, this comparison argues strongly against a generic imaging artifact, and clearly links the wings formation to the post-pulse evolution of the exciton population.

The laser was centered on $7S$, but the pulse bandwidth simultaneously addresses several states, approximately from $n=5$ up to the series limit  while limiting illumination above the band edge. The extracted lateral velocity is therefore an emission-weighted effective velocity of this manifold rather than a state-resolved value. It increases with excitation power in the same range where the time-integrated wings broaden, before saturating and decreasing at the highest powers (Fig.~\ref{fig:fig3}d). The power dependence of this apparent lateral velocity does not reflect a change in the carrier velocity: A broader angular distribution of the emitted light can modify both the spatial extent of the emission and the timing of its leading edge. The observed correlation is thus consistent with interaction-induced angular redistribution.

\subsection*{Polarization dynamics}

Interestingly, the spatial redistribution is also accompanied by a change in polarization. In the excitation geometry used here, the selection rules of \CuO impose a well-defined helicity relation between excitation and emission: a two-photon $\sigma^+_{IR}$ ($\sigma^{-}_{IR}$) infrared pump produces a cross-polarized $\sigma^{-}_Y$ ($\sigma^{+}_Y$) yellow emission, while co-circular emission is absent~\cite{Mund2018high,Mund2019Second,morin2026emission}. The nominally forbidden co-circular signal therefore provides a sensitive probe of polarization scrambling.

Figures~\ref{fig:fig4}a,b show time-energy images around the 7S emission in the two circular channels, with no spatial resolution (i.e., most of the signal originates from the beam center). The selection-rule-allowed channel contains the prompt response and the delayed exciton emission~\cite{morin2026emission}, as expected. As shown in Fig.~\ref{fig:fig4}c, in the nominally suppressed polarization channel ($\sigma^+_{IR},\sigma^+_Y$), the prompt response is strongly reduced while a delayed signal remains. The anomalous polarization is therefore not an instantaneous property of the nonlinear response, but develops in the delayed emission from the exciton population, on similar timescales to the formation of the spatial wings. Additionally, we observe no significant linear polarization, thus indicating that part of the emitted light has lost the polarization imposed by the optical selection rules. 

We quantify the polarization dynamics through the degree of circular polarization (DCP) relative to the selection-rule-allowed channel as
\[
\mathrm{DCP}(t)=
\frac{I_{\mathrm{cross}}(t)-I_{\mathrm{co}}(t)}
     {I_{\mathrm{cross}}(t)+I_{\mathrm{co}}(t)},
\]
where ``cross'' and ``co'' denote the emission helicity relative to the infrared pump. Here, too, the 3S state provides a control: within our sensitivity, its emission remains fully circularly polarized in the selection-rule-allowed helicity and shows no measurable depolarized component, consistent with the absence of spatial wings. For the higher states, $\mathrm{DCP}(t)$ decays on a few-picosecond timescale that accelerates with $n$ (Fig.~\ref{fig:fig4}d). Exponential fits to $\mathrm{DCP}(t)$ for each accessible $n$ yield a depolarization rate \(R_n(P)\), summarized in Fig.~\ref{fig:fig4}e. This rate increases with both \(n\) and excitation power over the same range where the wings appear and grow. We therefore use \(R_n(P)\) as an experimental proxy for the interaction-induced redistribution rate in the model. In particular, elastic momentum scattering can reduce the measured polarization even without microscopic spin relaxation, through the polarization transformation associated with changes of propagation direction and subsequent angular or path averaging~\cite{ivchenko1980reemission,
ivchenko1981polariton}. Additional spin relaxation effects may be occurring here, but this description is outside the scope of the present work. We also recorded the non-time-resolved spatial profile of the depolarization, which is shown and discussed in Supplementary Note~4.

\subsection*{Spatial coherence of the wing emission}

\begin{figure}[t]
\begin{center}
  \includegraphics[width=1.0\linewidth]{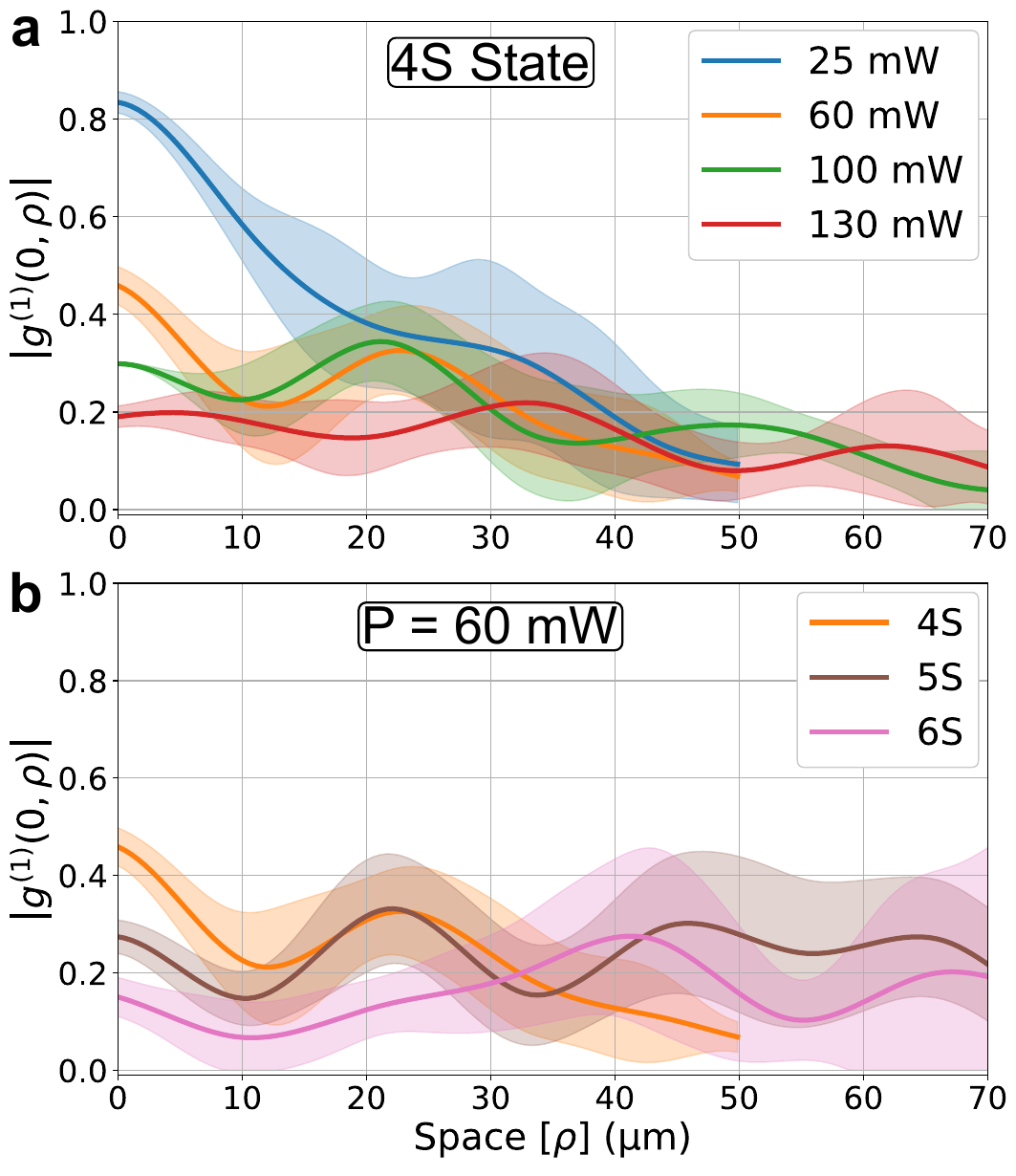}
  \caption{\textbf{Spatial coherence between the excitation region and the lateral emission.}
\textbf{a}, Modulus of the first-order coherence
$\left|g^{(1)}(0,\rho)\right|$ for the 4S state at several excitation powers. At low power, the central emission is highly coherent with its surroundings, whereas increasing power strongly reduces this coherence. Finite coherence nevertheless persists over the spatial extent of the wings.
\textbf{b}, $\left|g^{(1)}(0,\rho)\right|$ for the $4S$, $5S$ and $6S$ states at a fixed incident power of $60~\mathrm{mW}$. The coherence depends on principal quantum number, but remains finite throughout the lateral-emission region. In both panels, shaded areas indicate the uncertainty (standard deviation) estimated from the residuals between the directly normalized and spline-fitted coherence (Supplementary Note~5).}
  \label{fig:Coherence}
  \vspace{-0.5cm}
\end{center}
\end{figure}

The polarization measurements show that the wing emission is strongly scrambled, but do not establish whether it forms a diffuse incoherent background. We therefore measure the first-order spatial coherence
$\left|g^{(1)}(0,\rho)\right|$, taken at zero time delay, between the excitation region and the lateral emission using interferometric energy--space imaging (Methods and Supplementary Note~5). Figure~\ref{fig:Coherence}a shows the power dependence of $\left|g^{(1)}(0,\rho)\right|$ for the 4S state. At low excitation power, the central emission exhibits a high degree of spatial coherence with its surroundings. Increasing power strongly reduces this coherence, particularly close to the excitation axis. Nevertheless, a finite coherence of a few tenths persists over the spatial extent of the wings even at the highest powers.

A similar behavior is found when varying the principal quantum number at fixed power, as visible in Fig.~\ref{fig:Coherence}b. The coherence close to the excitation region decreases with increasing $n$, whereas the wing region retains a typically weak but finite coherence. The lateral emission therefore cannot be identified with a fully incoherent luminescence background. Instead, interaction-driven redistribution substantially reduces spatial coherence while leaving measurable field correlations between the excitation region and the wings.

\subsection*{Scattering model}

We next test whether the extended spatial profiles and their power and principal-quantum-number dependences can be accounted for by momentum redistribution occurring within the finite exciton lifetime. We use a minimal scalar model in which the measured profile is decomposed as
\begin{equation}
I(\rho) = w_0 I_0(\rho) + w_{\mathrm{def}} I_{\mathrm{def}}(\rho) + w_{\mathrm{XX}} I_{\mathrm{XX}}(\rho).
\label{eq:model_decomposition}
\end{equation}
Here, \(I_0\) is the unscattered central component, \(I_{\mathrm{def}}\) is the contribution from scattering on fixed charged defects, and \(I_{\mathrm{XX}}\) is the Rydberg--Rydberg scattering contribution.

Defect and Rydberg--Rydberg scattering are treated as competing Poisson processes, with rates \(\Gamma_{\mathrm{def}}\) and \(\Gamma_{\mathrm{XX}}\). The probability that at least one scattering event occurs during the exciton lifetime \(\tau_L\) is 
\begin{equation}
P_{\mathrm{sc}} = 1-\exp[-(\Gamma_{\mathrm{def}}+\Gamma_{\mathrm{XX}})\tau_L],
\label{eq:scattering_probability}
\end{equation}
giving
\begin{equation}
w_0=1-P_{\mathrm{sc}},
\qquad
w_j = \frac{\Gamma_j}{\Gamma_{\mathrm{def}}+\Gamma_{\mathrm{XX}}} P_{\mathrm{sc}},
\quad
j\in\{\mathrm{def},\mathrm{XX}\}.
\label{eq:model_weights}
\end{equation}
We neglect multiple scattering, an approximation expected to become less accurate as $P_{\mathrm{sc}}$ increases (Methods). This construction naturally produces a crossover from a predominantly unscattered profile when \((\Gamma_{\mathrm{def}}+\Gamma_{\mathrm{XX}})\tau_L\ll1\)
to a scattering-dominated profile when this quantity approaches or exceeds unity.

The fixed-defect component is calculated from the charge-induced-dipole potential \(V(r)=-C_4/r^4\)~\cite{kruger2020interaction,bergen2023large,morin2024characterization,tiwari2026low} (Methods). This power-independent channel provides a weak scattering background that increases with principal quantum number and persists in the limit of vanishing excitation density.

The density-dependent contribution is calculated from the van der Waals interaction \(U(r)=C_6/r^6\)~\cite{walther2018interactions,morawetz2023manybody,heckotter2021asymmetric,farenbruch2026interaction}. The interaction generates a momentum change that builds up until emission. Its distribution is obtained from the nearest-neighbor distribution of a frozen exciton gas, including the suppression of close pairs by Rydberg blockade and the finite exciton lifetime. To account for the radiative light-cone condition, only post-scattering exciton momenta within the radiative momentum shell are retained. Because the refractive index is larger at the emission wavelength than at the excitation wavelength, the initial exciton momentum is about $13\%$ smaller than that of a yellow photon in the crystal~\cite{farenbruch2026interaction}. The shell therefore selects the excitons that have received an appreciable momentum kick and filters out those that have barely interacted (Supplementary Note~6). Treating the emitted photons as rays propagating along the final exciton momentum, we map the resulting angular distribution onto the lateral coordinate $\rho$ at the exit face of the crystal, accounting for photon absorption with an effective absorption length of $100~\si{\micro\meter}$ estimated from transmission measurements. We estimate the scattering rate as
\begin{equation}
\Gamma_{\mathrm{XX}}=R_n(P)/A_{\mathrm{pol}},
\label{eq:depolarization_scattering}
\end{equation}
where \(R_n(P)\) is the measured depolarization rate and $A_{\mathrm{pol}}$ is the mean fractional loss of polarization per scattering event (Methods). Since the microscopic polarization transformation is not known, we treat $A_{\mathrm{pol}}$ as a single global parameter. Its value $A_{\mathrm{pol}}=0.5$ is set on the $5S$ profile at $75~\si{\milli\W}$ and used for all other states and powers (Supplementary Note~6). Rydberg--Rydberg scattering then dominates over defect scattering by at least an order of magnitude. This approach avoids introducing an adjustable scattering rate for each principal quantum number and excitation power, but can only partially account for the microscopic mechanisms at play~\cite{ivchenko1980reemission,ivchenko1981polariton}.

\begin{figure}[t]
\begin{center}
  \includegraphics[width=1.0\linewidth]{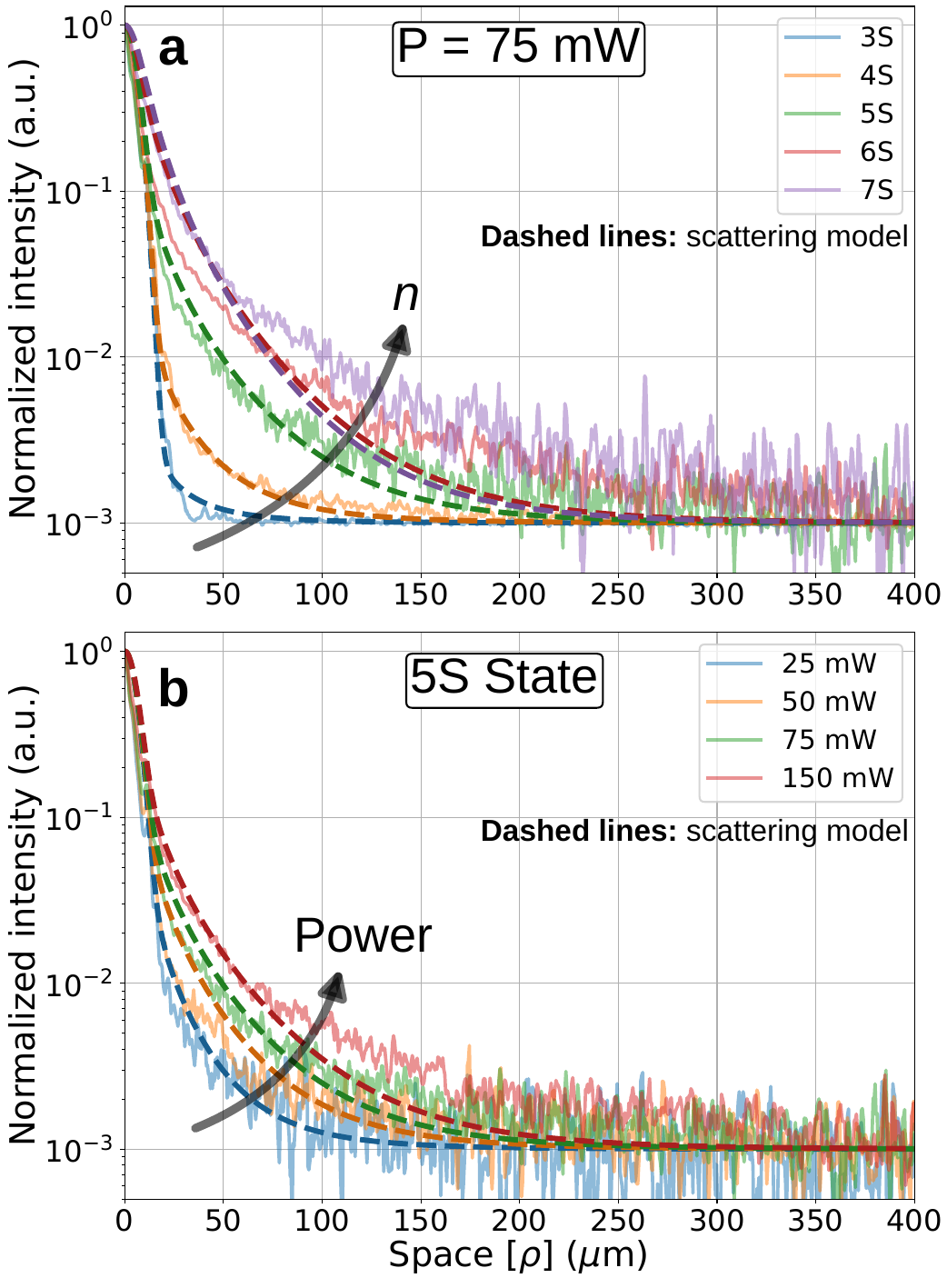}
  \caption{\textbf{Comparison between experiment and the model.}
Normalized spatial profiles for \textbf{a}, selected Rydberg states at an average incident infrared power of $75~\si{\milli\W}$, and \textbf{b}, the $5S$ exciton state at selected excitation powers. Solid curves show the experimental profiles and dashed curves the predictions of the scattering model. The model combines an unscattered central component, a power-independent fixed-defect contribution and a density-dependent Rydberg--Rydberg scattering contribution. Each component profile is normalized to unit integral over the lateral coordinate, so that the weights determine their relative contributions to the calculated spatial profile. The calculated profiles include the radiative momentum constraint, with the index mismatch between excitation and emission, and absorption during photon propagation.}
  \label{fig:Model}
  \vspace{-0.75cm}
\end{center}
\end{figure}

The model uses a single parameter set across all principal quantum numbers and excitation powers, and $A_{\mathrm{pol}}$ is the only parameter adjusted to the wings. All others are fixed from independent measurements or literature values (Methods). Figure~\ref{fig:Model} compares the resulting profiles with the experimental data for (a) different Rydberg states at a fixed excitation power of $75~\si{\milli\W}$ and (b) different excitation powers for the $5S$ exciton state. The model captures the increase in spatial extent with both principal quantum number and excitation power, and reproduces the overall shape of the spatial profiles. Quantitative deviations remain, especially at high $n$, and the model underestimates the wings beyond about $100~\si{\micro\meter}$. This reflects the limitations of the single-scattering approximation, which tends to underestimate the momentum redistribution, as well as the simplified description of the exciton ensemble. The calculated profiles depend only weakly on the sign and short-range form of the interaction (Supplementary Note~6). The wings therefore reveal the momentum transferred between excitons, but do not determine the interaction potential itself.

The model describes the spatial distribution of light reaching the exit face of the crystal, without explicitly accounting for its subsequent outcoupling. The well-defined propagation front and finite center-to-wing coherence strongly disfavor diffusive transport. Surface scattering could provide the transverse momentum required for outcoupling while preserving the spatial information encoded in the incident intensity distribution (Supplementary Note~7). A quantitative determination of scattering cross sections will require a wave description of the emission, propagation and outcoupling of light.

\subsection*{Discussion and conclusion}

Rydberg interactions suppress the simultaneous excitation of nearby excitons through blockade, but continue to act beyond the blockade radius. The spatial wings reveal the latter, providing direct access to the mechanical consequences of Rydberg interactions. The appearance of both spatial wings and depolarization exclusively in the delayed emission~\cite{morin2026emission}, together with their similar dependence on excitation power and principal quantum number, supports a common interaction-driven origin arising during the free evolution of the exciton population. Comparing the depolarization time with the exciton lifetime~\cite{Chakrabarti2025} reveals a crossover from a regime in which radiative decay is too fast for substantial momentum redistribution, to one in which scattering occurs within the exciton lifetime. Within our model, this crossover corresponds to $(\Gamma_{\mathrm{def}}+\Gamma_{\mathrm{XX}})\tau_L\sim1$ and happens between $n=5$ and $n=6$.

The saturation of the wingspan may reflect the combined effects of Rydberg blockade and the finite probability of scattering before emission. Its subsequent decrease at high powers does not necessarily imply weaker interactions, as blockade, lifetime reduction~\cite{Chakrabarti2025} and plasma formation~\cite{walther2020plasma,heckotter2018rydberg,farenbruch2026interaction} can substantially modify the exciton density. Interestingly, around $n=6$, the estimated blockade diameter approaches the optical wavelength inside the crystal (Supplementary Note~6), raising the possibility that blockade-induced spatial correlations influence the emission pattern. 

Beyond the present observations, resolving the scattered emission in space while retaining spectral and temporal resolution adds an angular dimension to conventional optical spectroscopy. Spectral separation from the pump and spatial separation from the central emission further enable sensitive measurements of coherence and polarization. 

Intriguingly, the momentum redistribution observed here and the nonlinear optical phase shifts previously measured in Rydberg excitons~\cite{morin2022self} may share a common microscopic origin, as interaction-induced phase gradients impart momentum. Combining spatial and phase-sensitive imaging could help distinguish coherent deflection from dissipative processes, a key step towards harnessing Rydberg interactions for optical switching and quantum gates~\cite{tiarks2019photon,evered2023parallel}. Structured optical excitation in thin crystals could ultimately extend this approach to individual exciton pairs. Controlling their separation and relative orientation would open a route to mapping the distance and angular dependence of their interactions~\cite{walther2018interactions}, bringing the degree of control achieved with ultracold Rydberg atoms~\cite{beguin2013direct,hollerith2019quantum} into a solid.

\section{Methods}

\subsection*{Experimental setup}

An infrared pulsed beam was focused into a [111]-oriented \CuO crystal to resonantly drive two-photon transitions to even-parity states of the yellow Rydberg series~\cite{Schweiner2017even,Mund2018high,rogers2022high,morin2026emission}. The $1/e^2$ infrared beam diameter of about $10~\si{\micro\meter}$ implies a Rayleigh length $z_R = 190~\si{\micro\meter}$ (confocal parameter $2z_R = 380~\si{\micro\meter}$), much larger than the $90~\si{\micro\meter}$ sample thickness (Supplementary Note~8). Therefore, we consider that the variation of the pump diameter through the crystal is negligible. The excitation strength reported here is the average incident infrared power \(P\). The absorbed infrared power and the absolute Rydberg exciton density were not measured directly, but were inferred from previous works~\cite{farenbruch2026interaction}. Further experimental details are given in Supplementary Note~1. The resulting yellow emission was collected in transmission after spectral rejection of the residual infrared light. Real-space images were recorded at the exit face of the crystal, while energy--space images were obtained by dispersing the emission along one camera axis and retaining spatial information along the other.

\subsection*{Profile analysis}

Spatial profiles were analyzed from one-dimensional line cuts \(I(x)\), where \(x\) is the transverse distance from the excitation axis. \(I(\rho)\) is the symmetrized version \(I(\rho=|x|)=(I(-x)+I(x))/2\). The lateral extent was quantified by the wingspan $\rho_{\mathrm{eff}}$, defined as the first moment of \(I(\rho)\) over a fixed analysis window much larger than the wing. Background subtraction, uncertainty estimation and robustness checks with respect to the analysis window are described in Supplementary Note~2. The saturation power is discussed as a function of the effective principal quantum number $n^\ast=n-\delta_S$, to account for the non-hydrogenic character of the low-lying Rydberg states. Its scaling is not associated with a specific microscopic saturation mechanism.

\subsection*{Time- and polarization-resolved measurements}

Time-resolved spatial images were acquired by imaging one spatial axis of the emission onto a streak camera with about $0.8~\si{\pico\second}$ resolution. The lateral onset velocity of the wings was extracted from the resulting space--time maps, by detecting the leading edge with an automated thresholding procedure and fitting its position with a straight line (Supplementary Note~3). Circular-polarization-resolved measurements were performed by selecting the two helicity channels of the yellow emission in the time-space, energy-space and time-energy configurations, where for the latter a spectrometer disperses the space axis into energy. Depolarization rates were extracted from the time-dependent degree of circular polarization.

The PR and DE were distinguished using the procedure established in Ref.~\cite{morin2026emission}. The PR was identified as the pulse-synchronous, instrument-limited component, while the DE was defined as the post-pulse emission remaining after subtraction of the prompt contribution. The spatial wings and the polarization dynamics were evaluated separately in these two temporal components.

\subsection*{Spatial coherence measurements}

First-order spatial coherence was measured by a Michelson interferometer placed before the spectrometer and operated at zero delay between the two arms. The individual-arm intensities $I_1(E,\rho)$ and $I_2(E,\rho)$ were recorded by successively blocking each arm. For the $g^{(1)}(0,\rho)$ data shown here, one of the arms was stretched optically so that its central emission  covered the whole field of view, thereby providing a flat $\rho=0$ reference across the sensor. For each Rydberg state, spatial intensity profiles were extracted over its corresponding spectral window. The fringe amplitude $A(E,\rho)$ was obtained from the two-arm interference image using Fourier sideband filtering, and the modulus of the first-order spatial coherence was determined as

\begin{equation}
    |g^{(1)}(0,\rho)|
    =
    \frac{A(E,\rho)}
    {2\sqrt{I_1(E,\rho)I_2(E,\rho)}}
\end{equation}

The fringe amplitude was fitted using a regularized cubic B-spline representation of the coherence to obtain the spatial profiles shown in Fig.~\ref{fig:Coherence}. Further details of the analysis and estimation of the uncertainty envelope are provided in Supplementary Note~5.

\subsection*{Model implementation}

The unscattered component \(I_0(\rho)\) was represented by a narrow Gaussian profile matching the measured excitation region. The fixed-defect profile \(I_{\mathrm{def}}(\rho)\) was calculated from classical exciton trajectories in the potential \(V(r)=-C_4/r^4\). The corresponding rate was evaluated as
\begin{equation}
\Gamma_{\mathrm{def}} = n_{\mathrm{def}}\sigma_{\mathrm{def}}v,
\end{equation}
where \(n_{\mathrm{def}}\) is the effective charged-defect density, \(\sigma_{\mathrm{def}}\) is the classical scattering cross section, and
\begin{equation}
v=\frac{p_{\mathrm{in}}}{m_X},
\qquad
p_{\mathrm{in}}=2\hbar k_{\mathrm{IR}},
\end{equation}
is the centre-of-mass velocity associated with the two-photon excitation momentum, with $m_X$ the exciton mass and $k_{\mathrm{IR}}$ the infrared wavevector inside the crystal. Because \(C_4\) follows the Rydberg polarizability \(C_4\propto(n^\ast)^7\), the classical cross section scales approximately as \(\sigma_{\mathrm{def}}\propto(n^\ast)^{7/2}\)~\cite{heckotter2017scaling,heckotter2024rydberg,bergen2023large}.

For the Rydberg--Rydberg component, exciton positions were described by the nearest-neighbour distribution of a spatially frozen gas. The short-distance probability was modified by a blockade factor. The classical motion of each pair under the van der Waals interaction \(C_6/r^6\) was integrated until emission, with exponentially distributed emission times of mean $\tau_L$, to obtain the distribution of momentum changes. Only post-scattering momenta within the radiative momentum shell were retained. This shell is centred on the momentum $\hbar k_Y$ of a yellow photon in the crystal, with $k_Y=33.6~\si{\micro\meter}^{-1}$, whereas the initial exciton momentum corresponds to $2k_{\mathrm{IR}}=29.1~\si{\micro\meter}^{-1}$~\cite{farenbruch2026interaction}. The corresponding exit-plane distribution was calculated using classical propagation geometry, including photon absorption with an effective absorption length of $100~\si{\micro\meter}$, averaged over the excitation depth in the crystal and convolved with \(I_0(\rho)\).

All model parameters are kept fixed across the power and principal quantum number series. The exciton lifetimes $\tau_L(n,P)$ and depolarization rates $R_n(P)$ are from independent time-resolved measurements~\cite{Chakrabarti2025}. The Rydberg--Rydberg interaction coefficients $C_6(n)$ are calculated following Ref.~\cite{walther2018interactions}, while the unblocked exciton density is estimated by adapting the method of Ref.~\cite{farenbruch2026interaction}. The effective blockade volume is independently extracted from the power-dependent 
saturation of the integrated central emission intensity and used to account for blockade-induced saturation of the exciton density, as detailed in the Supplementary Note 6. For the defect contribution, the scattering centers are taken to be doubly charged ($Z=2$), and a single effective defect density $n_{\mathrm{def}}=2\times10^{10}~\mathrm{cm}^{-3}$ is used throughout~\cite{morin2024characterization}. This value is not fitted to the spatial profiles, but is fixed from the independently estimated local crystal quality and the observed maximum Rydberg principal quantum number.

The relative weights of the unscattered, defect-scattered and Rydberg--Rydberg-scattered components were calculated from Eqs.~\eqref{eq:scattering_probability} and \eqref{eq:model_weights}. Measured exciton lifetimes were used for \(\tau_L\)~\cite{Chakrabarti2025}. Here, $w_j$ is the probability that the first scattering event belongs to channel $j$. We associate the resulting emission with the corresponding single-scattering profile and neglect subsequent scattering events and the interplay between the two scattering channels. In a simple kinetic picture of independent scattering events, the depolarization rate is related to the scattering rate through $R_n=A_{\mathrm{pol}}\Gamma_{\mathrm{XX}}$, where $A_{\mathrm{pol}}=1$ corresponds to complete polarization randomization per event. We use $A_{\mathrm{pol}}=0.5$ throughout. The fixed-defect density and interaction parameters were held constant across the power series. The calculated profiles were processed using the same spatial window and normalization procedure as the experimental line cuts. Full analytical expressions, parameter values, numerical procedures and sensitivity tests are provided in Supplementary Note~6.

\section{Data availability}
The data supporting the findings of this study are available from the corresponding author upon reasonable request. Source data will be provided with this paper.

\section{Code availability}
The analysis and modeling code used in this study is available from the corresponding author upon reasonable request.\\

\section{Author contributions}
P.C. and K.M. contributed equally to setting up the main experiment, performing the measurements and analyzing the experimental data. P.C. additionally performed supporting experiments and their analysis, assisted in implementing the theoretical model and contributed to the preparation of the manuscript. S.K.T. and H.E.D.B. contributed to the development and implementation of the theoretical model and explored complementary theoretical approaches. M.M. and D.L. provided technical assistance during the experiments. X.M. provided scientific guidance and contributed to the revision of the manuscript. V.W. conceived the theoretical framework, supervised the theoretical investigations, and contributed to the preparation of the manuscript. T.B. conceived the project, guided the design of the experimental methodology, contributed to the experimental setup and the development of the theoretical model, led the interpretation of the data, oversaw the scientific direction of the project and led the writing of the manuscript.

\section{Competing interests}
The authors declare no competing interests.

\section{Acknowledgements}
This work has been supported through the ANR grant ANR-21-CE47-0008 (PIONEEReX), through the EUR grant NanoX ANR-17-EURE-0009 in the framework of the ``Programme des Investissements d'Avenir'', through the Junior Professor Chair grant ANR-22-CPJ2-0092-01 and co-financed by the European Union through the European fund for regional development FEDER-FSE+ 2021--2027 OCC008914. VW acknowledges support by the National Science Foundation under Award $\#$PHYS-2409630.

\bibliographystyle{apsrev4-2}
\bibliography{references}

\end{document}


\title{Supplementary Information for\\
\emph{Imaging interaction-induced momentum transfer of frozen Rydberg excitons}}

\author{Poulab Chakrabarti}
\email{chakrabarti@insa-toulouse.fr}
\affiliation{Univ Toulouse, INSA Toulouse, CNRS, LPCNO, Toulouse, France}
\author{Kerwan Morin}
\affiliation{Univ Toulouse, INSA Toulouse, CNRS, LPCNO, Toulouse, France}
\author{Shiva Kant Tiwari}
\affiliation{Department of Chemistry, Purdue University, West Lafayette, Indiana 47907, USA}
\author{Hiram E. Díaz Berríos}
\affiliation{Elmore Family School of Electrical and Computer Engineering, Purdue University, West Lafayette, Indiana 47907, USA}
\author{Maxime Mauguet}
\affiliation{Univ Toulouse, INSA Toulouse, CNRS, LPCNO, Toulouse, France}
\author{Delphine Lagarde}
\affiliation{Univ Toulouse, INSA Toulouse, CNRS, LPCNO, Toulouse, France}
\author{Xavier Marie}
\affiliation{Univ Toulouse, INSA Toulouse, CNRS, LPCNO, Toulouse, France}
\affiliation{Institut Universitaire de France, Paris, France}
\author{Valentin Walther}
\affiliation{Department of Chemistry, Purdue University, West Lafayette, Indiana 47907, USA}
\affiliation{Department of Physics and Astronomy, Purdue University, West Lafayette, Indiana 47907, USA}
\author{Thomas Boulier}
\email{boulier@insa-toulouse.fr}
\affiliation{Univ Toulouse, INSA Toulouse, CNRS, LPCNO, Toulouse, France}

\date{\today}

\maketitle

\setcounter{figure}{0}
\setcounter{table}{0}
\setcounter{equation}{0}
\renewcommand{\thefigure}{S\arabic{figure}}
\renewcommand{\thetable}{S\arabic{table}}
\renewcommand{\theequation}{S\arabic{equation}}

\section*{Supplementary Note 1: Details of the experimental configurations}
\setcounter{subsection}{0}
\label{sec:expdetails}
\begin{figure*}[htbp]
    \centering
    \includegraphics[width=1\textwidth]{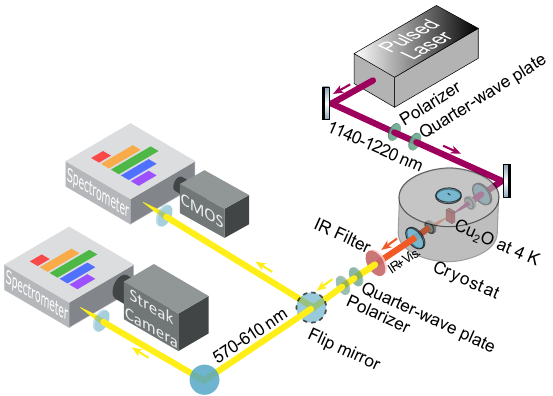}
    \caption{\textbf{Schematic experimental setup.}
A pulsed Ti:sapphire laser pumps an optical parametric oscillator (OPO) to provide tunable infrared (IR) excitation. The circularly polarized IR pulses ($\sigma^{+}_{\mathrm{IR}}$) are focused onto the \CuO{} crystal inside the cryostat along the [111] crystallographic direction. The resulting yellow emission from the resonantly excited even-parity Rydberg excitons is collected in transmission. A quarter-wave plate and polarizer select the right- or left-circularly polarized ($\sigma^{+}_{\mathrm{Y}}$ or $\sigma^{-}_{\mathrm{Y}}$) yellow emission. The signal is then directed to either a CMOS camera or a streak camera coupled to a spectrometer for either energy--space-resolved imaging or space--time- and energy--time-resolved imaging.
}
    \label{fig:S_setup}
\end{figure*}
A $90~\mu\mathrm{m}$-thick natural \CuO{} crystal, cut normal to the [111] crystallographic direction and highly polished to obtain optically flat surfaces, is maintained at a temperature of $4~\mathrm{K}$ in a closed-cycle helium-flow cryostat. A schematic of the experimental setup is shown in Figure~\ref{fig:S_setup}.

A pulsed Ti:sapphire laser ($80~\mathrm{MHz}$ repetition rate, $\sim1.7~\si{\pico\second}$ pulse duration) pumps an optical parametric oscillator (OPO), providing tunable infrared excitation in the $1140$--$1220~\mathrm{nm}$ wavelength range, corresponding to half the Rydberg-exciton transition energy. The temporal duration of the pulse is determined from a hyperbolic-secant fit to the autocorrelation trace. The spectral full width at half maximum (FWHM) of the OPO pulses is tunable from $1.6~\mathrm{nm}$ to $4~\mathrm{nm}$. Since the second-harmonic-generation (SHG) efficiency in \CuO{} depends on the polarization of the incident light, circularly polarized excitation is used to maximize the SHG signal~\cite{Mund2018high}.

The IR beam is focused onto the sample to a $1/e^2$ diameter of
$\sim10~\si{\micro\meter}$, corresponding to a Rayleigh length
$z_R = 190~\si{\micro\meter}$ (confocal parameter
$2z_R = 380~\si{\micro\meter}$). The beam size therefore remains
practically constant across the full sample thickness, as illustrated
schematically in Fig.~1(a) of the main text. The excitation strength
reported throughout this work is the average incident infrared power $P$. The excitation propagates along the [111] crystallographic axis, for
which SHG is symmetry-allowed~\cite{Mund2018high}. Under these conditions,
two-photon selection rules allow resonant excitation of even-parity
Rydberg states, followed by quadrupole emission to the ground
state~\cite{Schweiner2017even,Mund2018high,rogers2022high,morin2026emission}. The resulting yellow emission is collected in transmission after blocking the residual IR pump with a filter. The collected signal is then directed to two detection systems, providing either energy--space-resolved spectroscopy or space--time- and energy--time-resolved spectroscopy, as described below.

\subsection{Energy--space-resolved spectroscopy}
The real-space image of the exit plane of the \CuO{} crystal is imaged onto the vertical entrance slit of a spectrometer coupled to a monochrome CMOS camera. The spectrometer provides an energy resolution of $\sim100~\si{\micro\electronvolt}$. The resulting images simultaneously resolve photon energy along the horizontal axis and spatial position on the sample along the vertical axis [Fig.~1b and c of main text]. The spatial resolution of this setup is $\sim0.5~\si{\micro\meter}$. This configuration is used to characterize the anomalous lateral emission from individual, spectrally resolved excitonic states.

\subsection{Time-resolved spectroscopy}
Time-resolved measurements are performed using a streak camera 
(Hamamatsu C10910) with an absolute temporal resolution of  $0.8~\si{\pico\second}$. The streak camera is coupled to a spectrometer 
in two different configurations to acquire space--time- and 
energy--time-resolved images.

\subsubsection{Space--time-resolved spectroscopy}

In this configuration, the spectrometer entrance slit, onto which the sample plane is imaged, is fully opened. The signal is redirected towards the streak camera by a mirror inside the spectrometer. The resulting images resolve spatial position along the horizontal axis and time along the vertical axis.  This configuration sacrifices spectral resolution but provides the best temporal resolution. Due to the finite spectral width of the excitation laser ($\sim1.7~\mathrm{nm}$), the detected signal can contain contributions from multiple excitonic states, particularly for excitation resonant with Rydberg states with $n \geq 4$. For example, for the 7S-resonant excitation shown in Fig.~3b of main text, the detected signal contains contributions approximately from $n=5$ up to the series limit. This configuration is used to investigate the formation dynamics of the anomalous lateral emission.

\subsubsection{Energy--time-resolved spectroscopy}
For these measurements, the mirror inside the spectrometer is replaced by a grating, providing both temporal and spectral resolution within the limits set by the time--energy uncertainty relation. The spectrometer entrance slit is narrowed to provide spectral resolution. To optimize the compromise between spectral and temporal resolution, beam blockers are placed inside the spectrometer such that a part of the central region of the grating is utilized. This reduces spectral resolution but significantly improves the temporal resolution compared with the unmodified grating configuration. The resulting images resolve photon energy along the horizontal axis and time along the vertical axis [Fig.~4a and b of main text]. With this configuration, a temporal resolution (fastest fittable exponential decay) of about $1.5~\si{\pico\second}$ can typically be achieved, while maintaining sufficient spectral resolution to clearly resolve states up to $n\simeq7$ state~\cite{Chakrabarti2025, morin2026emission}.

This configuration is used to investigate the temporal dynamics of the emitted photon polarization for individual excitonic states, using the polarization-resolved detection scheme described below.

\subsection{Polarization-resolved energy--space and energy--time imaging}

For all measurements, the two-photon IR pump is kept right-handed circularly polarized ($\sigma^{+}_{\mathrm{IR}}$). In the collection path, after filtering out the residual IR pump, a circular-polarization selection setup is placed before the spectrometer, as shown in Fig.~\ref{fig:S_setup}. It consists of a quarter-wave plate followed by a Glan--Thompson linear polarizer. The pass axis of the polarizer is kept fixed, while the fast axis of the quarter-wave plate is oriented at either $45^\circ$ or $135^\circ$ with respect to the pass axis to selectively detect the $\sigma^{-}_{\mathrm{Y}}$ or $\sigma^{+}_{\mathrm{Y}}$ component of the yellow emission, respectively.

This polarization-selection scheme is used for both energy--space-resolved measurements (see Supplementary Note~4) and energy--time-resolved measurements (see Fig.~4 and the corresponding discussion in the main text).

\section*{Supplementary Note 2: Spatial-profile analysis and wingspan}
\setcounter{subsection}{0}
\label{sec:profiles}
\begin{figure*}[htbp]
    \centering
    \includegraphics[width=1\textwidth]{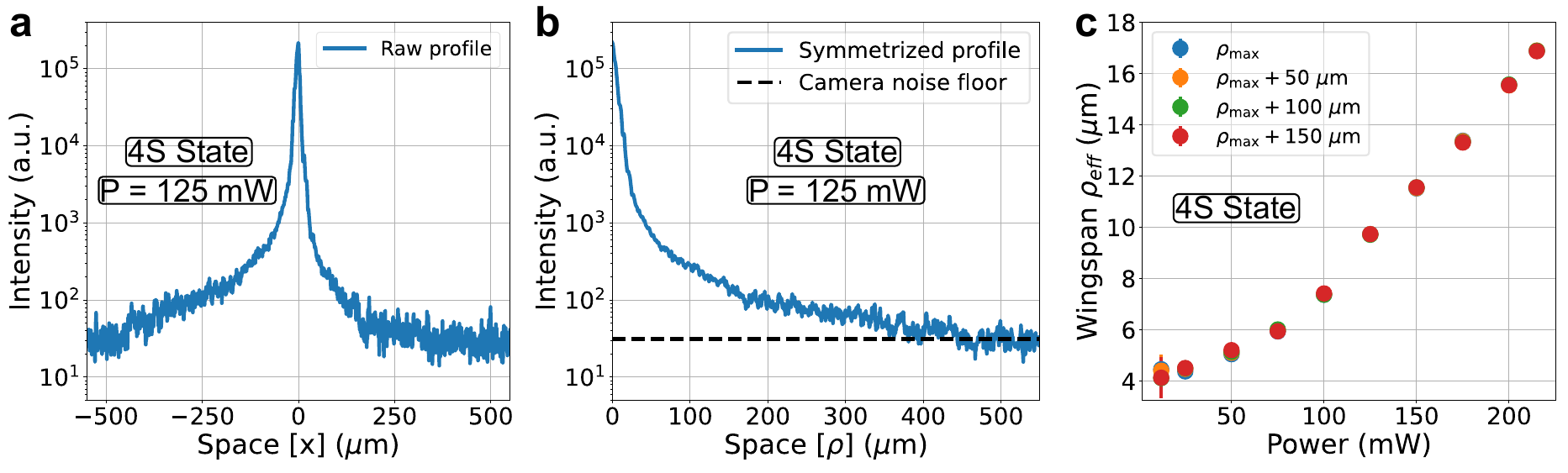}
    \caption{\textbf{Spatial-profile processing and robustness.}
    \textbf{a}, Raw spatial intensity profile $I_{raw}(x)$ of the emission around the $4S$ resonance at an excitation power of $125~\mathrm{mW}$. \textbf{b}, Corresponding symmetrized (left-right wings averaged) spatial profile $I_{raw}(\rho)$. The camera noise floor is indicated by the black dashed line. 
    \textbf{c},  Extracted wingspan of the $4S$ state as a function of excitation power for different upper integration limits, ranging from $\rho_{\max}$ to $\rho_{\max}+150~\mu\mathrm{m}$ in steps of $50~\mu\mathrm{m}$ (solid circles).
    }
    \label{fig:S_Rho_Eff}
\end{figure*}

Figure~\ref{fig:S_Rho_Eff}a shows the raw intensity profile $I_{raw}(x)$ obtained from a line cut around the resonant emission of the $4S$ state at an average IR excitation power of $125~\mathrm{mW}$, where $x$ denotes the transverse coordinate relative to the excitation axis. The line-cut width is chosen to match the linewidth of the corresponding Rydberg state along the energy axis. The profile is symmetrized about $x=0$ to obtain the average one-sided profile,

\begin{equation}
 I_{raw}(\rho=|x|)=\frac{I_{raw}(-x)+I_{raw}(x)}{2}
 \label{eq:symmetrize}
\end{equation}

as shown in panel b. The camera noise floor is determined from the average pixel intensity in a signal-free region of the profile. It varies with the exposure time and gain of the camera.

This procedure is repeated for all spatial profiles measured at different Rydberg states and excitation powers. For each profile, the corresponding camera noise floor is subtracted before normalization to the intensity at $\rho=|x|=0$. The resulting symmetrized, noise-floor-subtracted, and normalized spatial profile is hereafter denoted as $I(\rho)$, to distinguish it from the raw profile $I_{raw}(x)$. Figure~2a of the main text shows the power-dependent $I(\rho)$ profiles of the $4S$ state. The intensity is plotted on a logarithmic scale to highlight the weak signal in the spatial wings. To avoid the divergence at zero intensity on the logarithmic scale, a small offset of $0.001$ is added to each profile, effectively representing the camera noise floor.

To quantify the spatial extent of the wings in a model-agnostic manner, without assuming a specific functional form for the spatial profile, we define an effective wingspan $\Reff$ from the first moment of each $I(\rho)$ over a fixed analysis interval $[0,\rho_{\max}]$:

\begin{equation}
 \Reff=
 \frac{\displaystyle\int_0^{\rho_{\max}}\rho I(\rho)\,d\rho}
 {\displaystyle\int_0^{\rho_{\max}} I(\rho)\,d\rho}
 \label{eq:ReffSI}
\end{equation}

The upper integration limit $\rho_{\max}$ is determined using a consistent criterion based on where the spatial emission profile approaches the background level. To minimize the influence of local noise fluctuations, the intensity profile is dynamically averaged over several neighboring spatial points. The end of the spatial wing is identified as the position where the averaged intensity first reaches the background level. The integration range is then extended by an additional $50~\mu\mathrm{m}$ beyond this position, and the resulting coordinate is taken as $\rho_{\max}$ to ensure that the full spatial wing is included in the calculation.

Figure~\ref{fig:S_Rho_Eff}c compares the calculated $\Reff$ of the $4S$ state for different upper integration limits, ranging from $\rho_{\max}$ to $\rho_{\max}+150~\mu\mathrm{m}$. The extracted values remain nearly unchanged over most of the excitation-power range, demonstrating the robustness of the method against variations in the choice of the upper integration limit. A small deviation is observed at lower excitation powers, where the lower signal-to-noise ratio makes the extracted $\Reff$ more sensitive to noise fluctuations in the signal-free region. Extending the integration range further into this region includes additional fluctuations, particularly negative values below the subtracted noise floor, which can artificially reduce the calculated $\Reff$.

\subsection{Error bars of the extracted wingspan $\Reff$}
The uncertainty in the extracted wingspan $\Reff$ is estimated from two contributions: fluctuations in the subtracted noise floor ($\sigma_{\Reff,\mathrm{floor}}$) and variations in the upper integration limit ($\sigma_{\Reff,\rho_{\max}}$). The former provides the dominant contribution, as the extracted $\Reff$ remains largely insensitive to the choice of $\rho_{\max}$, as demonstrated in Fig.~\ref{fig:S_Rho_Eff}c. The latter is estimated from the difference between the values obtained using $\rho_{\max}$ and $\rho_{\max}+200~\mu\mathrm{m}$.

Assuming these two contributions to be independent, the final error bar is calculated using the root-sum-of-squares (RSS) method:
\[
\sigma_{\Reff}
=
\sqrt{
\sigma_{\Reff,\mathrm{floor}}^2
+
\sigma_{\Reff,\rho_{\max}}^2
}
\]

\subsection{Power-law and saturation fits}

The power dependence of the extracted wingspan $\Reff$ is fitted phenomenologically using the saturating quadratic function
\begin{equation}
\Reff(P)
=
\frac{aP^2}{1+\left(P/P_{\mathrm{sat}}\right)^2}+b
\label{eq:sat_quad}
\end{equation}
where $P$ is the average excitation power, $P_{\mathrm{sat}}$ is the characteristic saturation power, $a$ determines the initial quadratic power dependence, and $b$ is an offset. The resulting fits are shown by the red dashed lines in Fig.~2b of the main text.

The extracted saturation powers are subsequently fitted using the power-law dependence
\begin{equation}
P_{\mathrm{sat}} \propto (n-\delta_S)^{-\gamma}
\end{equation}
where $\delta_S=0.56$ is the quantum defect of the $S$-Rydberg exciton series~\cite{rogers2022high}. The fit yields $\gamma=6.6\pm0.2$.

\section*{Supplementary Note 3: Space--time-resolved propagation and lateral velocity estimation}
\setcounter{subsection}{0}
\label{sec:speed}
\begin{figure*}[htbp]
    \centering
    \includegraphics[width=0.7\textwidth]{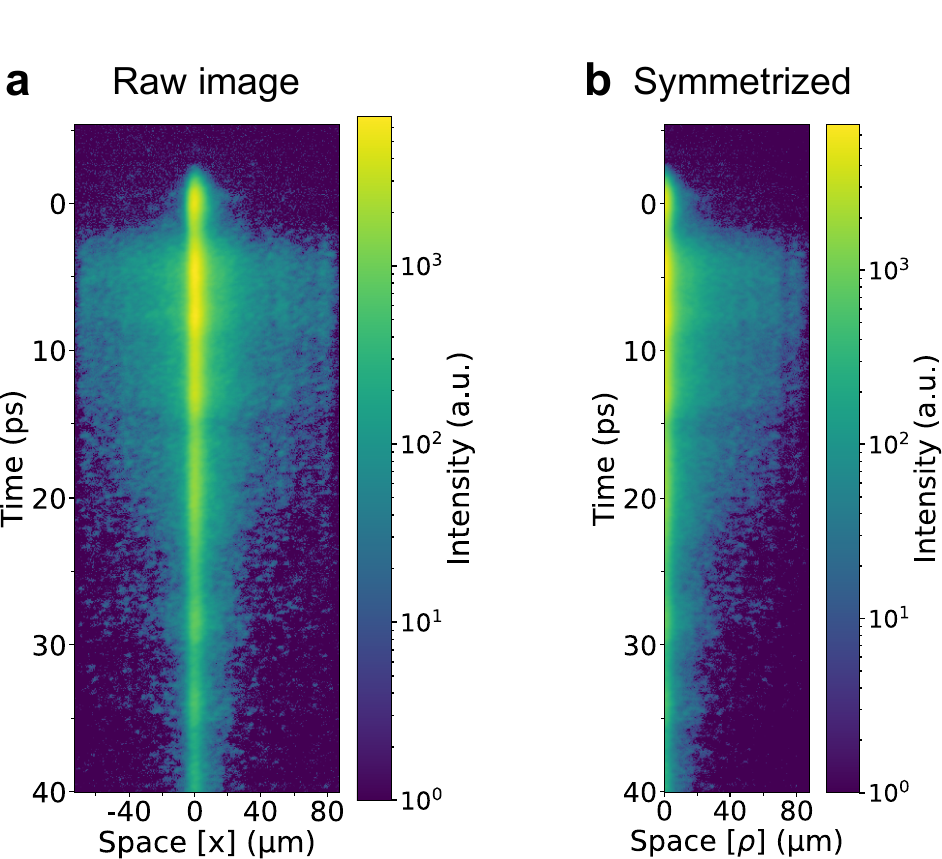}
    \caption{\textbf{Space-time resolved propagation.}
    \textbf{a}, Raw space-time streak camera image of the emission with the pulsed excitation centered on the $7S$ resonance at an average pump power of $100~\mathrm{mW}$.
    \textbf{b}, Corresponding symmetrized image obtained by averaging the left and right halves of the image about the spatial center ($x=0$).}
    \label{fig:speed}
\end{figure*}

The time-resolved spatial emission was recorded using a streak camera, with the horizontal and vertical axes representing space ($x$) and time ($t$), respectively. The excitation laser was centered on the $7S$ resonance, with a spectral bandwidth simultaneously addressing several Rydberg exciton states, approximately from $n=5$ up to the series limit, at an average excitation power of $100~\mathrm{mW}$. The original spatially resolved streak image is shown in Fig.~\ref{fig:speed}(a). To obtain a symmetrized representation of the emission, the image was folded about the spatial center ($x=0$) by averaging the intensities at equal distances on either side,
\begin{equation}
    I_{\mathrm{sym}}(t,\rho)
    =
    \frac{I(t,+\rho)+I(t,-\rho)}{2},
\end{equation}

where $\rho=|x|$ denotes the distance from the emission center. The resulting symmetrized image is shown in Fig.~\ref{fig:speed}(b), which is also presented in Fig.~3b of the main text.

To quantify the lateral expansion of the emission wings, the symmetrized spatial intensity profiles ($I_{\mathrm{sym}}$ vs.\ $\rho$) at each time delay were normalized to their central intensity ($I_{\mathrm{sym}}$ at $\rho=0$), as shown in Fig.~3c of the main text. At selected consecutive time points near the onset of the wings, spatial intensity profiles were obtained by averaging over five temporal pixels centered at each selected time point. The outer region of each profile was fitted with a piecewise-linear function,

\begin{equation}
    I_{\mathrm{fit}}(t,\rho)
    =
    \begin{cases}
        m(t)[\rho-\rho_{\mathrm{front}}(t)],
        & \rho < \rho_{\mathrm{front}}(t),\\
        0,
        & \rho \geq \rho_{\mathrm{front}}(t),
    \end{cases}
\end{equation}

where $m(t)<0$ is the fitted slope and $\rho_{\mathrm{front}}(t)$ is the transition point between the linearly decreasing intensity and the constant zero baseline. This transition point was identified as the wing-front position, providing an automated thresholding procedure without imposing
a fixed intensity cutoff. The extracted wing-front positions were subsequently fitted with a straight line over the selected temporal interval. The fitted slope and its uncertainty yield the effective lateral propagation velocity and its associated uncertainty, respectively. The extracted wing-front positions for an average pump power of $100~\mathrm{mW}$, together with the linear fit, are shown in Fig.~3c of the main text.

\section*{Supplementary Note 4: Spatial dependence of Rydberg-exciton depolarization}
\setcounter{subsection}{0}
\label{sec:space_depol}

\begin{figure*}[htbp]
    \centering
    \includegraphics[width=1\textwidth]{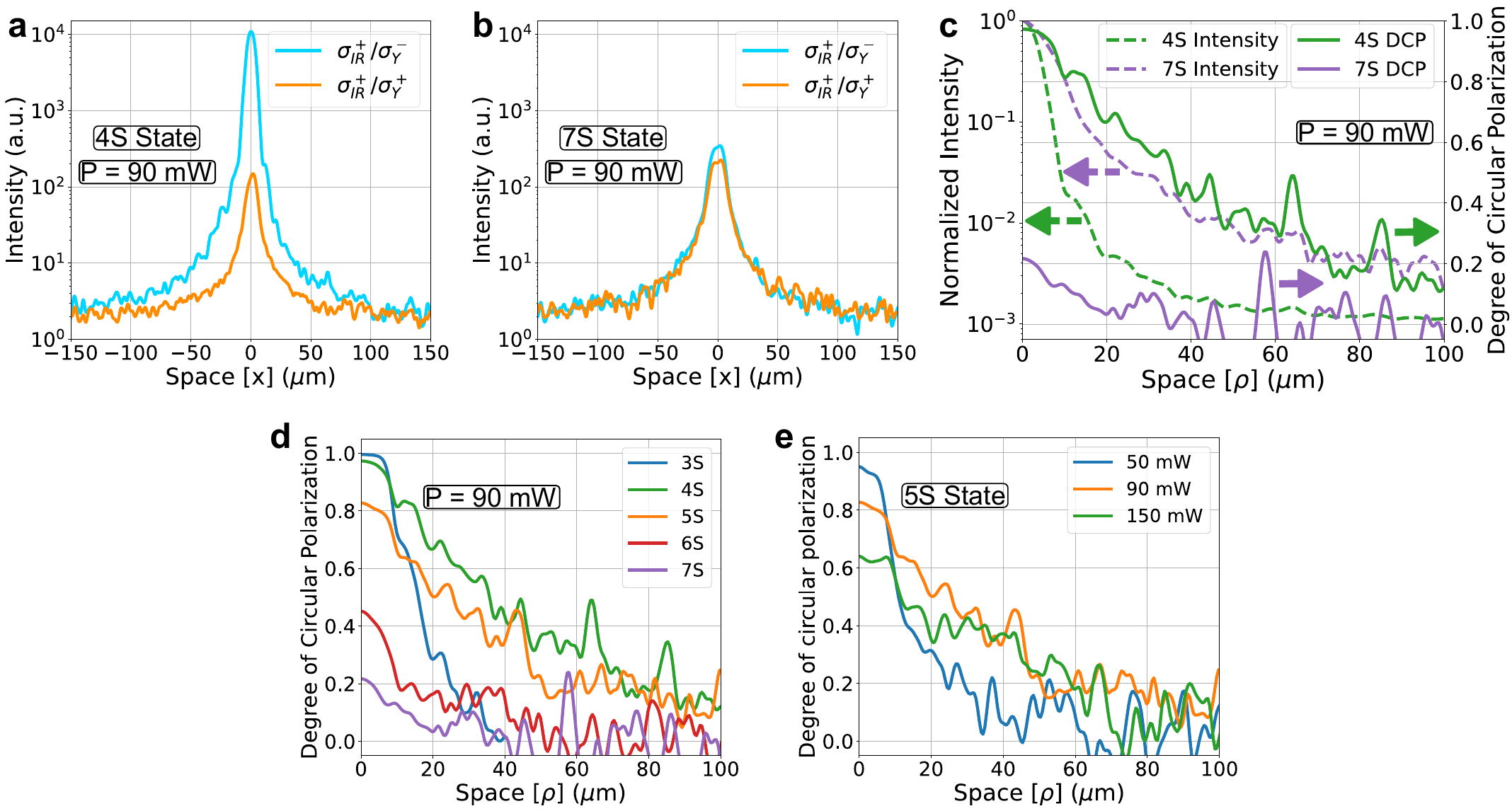}
    \caption{\textbf{Spatial dependence of polarization-resolved Rydberg emission.}
    Spatial profiles of the emission from the \textbf{a}, $4S$ and \textbf{b}, $7S$ states at an average excitation power of \(90~\mathrm{mW}\), measured in the selection-rule-allowed cross-circular channel (\(\sigma^+_{IR}/\sigma^-_Y\), blue) and the nominally suppressed co-circular channel (\(\sigma^+_{IR}/\sigma^+_Y\), orange).
    \textbf{c}, Comparison of the symmetrized (left-right wing-averaged) normalized intensity profile $I(\rho)$ (dashed lines, left axis) and the corresponding degree of circular polarization (DCP) (solid lines, right axis) for the $4S$ (green) and $7S$ (purple) states.
    \textbf{d}, Symmetrized DCP profiles for all measured Rydberg states at an average excitation power of \(90~\mathrm{mW}\).
    \textbf{e}, Symmetrized DCP profiles of the $5S$ state at three different excitation powers.}
    \label{fig:S_DCP_space}
\end{figure*}

To investigate how the polarization of the light emitted from Rydberg states evolves spatially away from the excitation region, we compare the polarization-resolved spatial profiles of different Rydberg states. Figure~\ref{fig:S_DCP_space}a and b show the spatial profiles of the emission measured in the selection-rule-allowed cross-circular (blue) and nominally suppressed co-circular (orange) polarization channels for the resonantly excited $4S$ and $7S$ states, respectively. The average excitation power was maintained at $90~\mathrm{mW}$ for both cases. While the emission near the excitation center retains a finite polarization contrast, the two channels progressively approach each other with increasing distance, revealing a spatial depolarization of the wings. This behavior becomes increasingly pronounced for higher Rydberg states. The degree of circular polarization (DCP) is calculated from

\begin{equation}
\mathrm{DCP}(x)=
\frac{I_{\mathrm{cross}}(x)-I_{\mathrm{co}}(x)}
     {I_{\mathrm{cross}}(x)+I_{\mathrm{co}}(x)}
\end{equation}

Panel c of Fig.~\ref{fig:S_DCP_space} compares the symmetrized spatial intensity profiles $I(\rho)$ (dashed lines, left axis) of the $4S$ and $7S$ states, normalized at the center $(\rho=0)$, with their symmetrized DCP (solid lines, right axis) as a function of space. At the center, the DCP decreases from nearly 1 for the $4S$ state to about 0.2 for the $7S$ state. Although $7S$ exhibits a larger wing span (purple dashed line) compared with $4S$ (green dashed line) at this excitation power, its DCP decreases to zero much faster with increasing distance. We attribute this to exciton--exciton scattering, the probability of which is significantly higher for $7S$. Such scattering not only redistributes the momentum of the emitted photons, giving rise to the larger wings, but also randomizes their polarization. Multiple scattering events can additionally redirect photons towards the optical axis, thereby reducing the polarization even near the center.

Figure~\ref{fig:S_DCP_space}d compares the symmetrized (left-right average) $DCP(\rho)$ for all Rydberg states at a fixed excitation power of $90~\mathrm{mW}$. The DCP at the center as well as in the wings decreases with increasing principal quantum number. The spatial dependence of $DCP(\rho)$ for the same $5S$ state at different excitation powers is compared in Fig.~\ref{fig:S_DCP_space}e. With increasing power, the exciton density increases, which in turn enhances the probability of exciton-exciton interactions. As a result, the DCP at $\rho=0$ gradually decreases with increasing power. In the wings, two competing effects come into play: with increasing power, the spatial extent of the wings increases, while at the same time the emission becomes increasingly depolarized. Consequently, at sufficiently high powers (see the $90~\mathrm{mW}$ and $150~\mathrm{mW}$ data) and sufficiently far from the center, the $DCP(\rho)$ profiles approach and eventually overlap with each other.

\section*{Supplementary Note 5: Analysis of spatial coherence}
\setcounter{subsection}{0}
\label{sec:g1}
\begin{figure*}[htbp]
    \centering
    \includegraphics[width=0.7\textwidth]{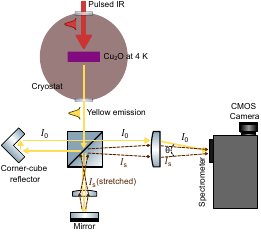}
    \caption{\textbf{Space--energy-resolved off-axis interferometer.}
    Schematic of the balanced Michelson interferometer with the two arms recombined at an angle $\theta$, producing spatial fringes along the spectrometer slit. In one arm, a plano-convex lens stretches the central emission to cover the whole field of view ($I_S$), providing a nearly uniform $\rho=0$ reference that interferes with the unmodified signal $I_0$.
    }
    \label{fig:S_g1}
\end{figure*}

Figure~\ref{fig:S_g1} shows a schematic representation of the balanced Michelson interferometer used for spatial-coherence measurements. The yellow emission from the resonantly excited even-parity Rydberg excitons is equally divided between the two arms of the interferometer placed before the spectrometer. These two signals are recombined at a small angle $\theta$ at the entrance slit of the spectrometer, producing interference fringes along the spatial (vertical) direction, while the signal is spectrally resolved along the horizontal direction. 
A plano-convex lens with a focal length shorter than the arm length is  placed in front of the mirror in one arm of the interferometer. It expands the central portion of the signal ($I_S$) to cover the entire field of view, providing a nearly uniform $\rho=0$ reference. This stretched reference interferes with the unmodified image $I_0$ from the other arm, enabling measurement of the first-order spatial coherence $g^{(1)}(0,\rho)$ between the central excitation region and the lateral emission.

Signals from the individual arms, $I_0$ and $I_S$, were recorded by successively blocking the opposite arm, while $I_F$ denotes the combined interference image with both arms open. For each $S$-exciton state, a vertical line cut over the corresponding spectral range was extracted from the three images, yielding the spatial intensity profiles $I_0(E,\rho)$, $I_S(E,\rho)$, and $I_F(E,\rho)$. The oscillatory interference contribution was then isolated by subtracting the individual-arm intensities,

\begin{equation}
D(E,\rho)=I_F(E,\rho)-I_0(E,\rho)-I_S(E,\rho)
\end{equation}

A Fourier transform of $D(E,\rho)$ separates the interference fringes into positive- and negative-frequency sidebands. The positive-frequency sideband was selected using a spatial-frequency filter, and an inverse Fourier transform was performed to recover the complex fringe envelope. Its modulus, corrected for the contribution of the selected single 
sideband, gives the local fringe amplitude
$A(E,\rho)=2|C(E,\rho)|$, from which the first-order spatial 
coherence was determined using two complementary methods. First,
$|g^{(1)}(0,\rho)|$ was obtained by direct normalization,
\begin{equation}
    |g^{(1)}(0,\rho)|
    =
    \frac{A(E,\rho)}
    {2\sqrt{I_0(E,\rho)I_S(E,\rho)}}
\end{equation}
This direct estimate becomes increasingly noisy away from the 
excitation center, where the individual-arm intensities become weak.

To obtain a more robust spatial coherence profile, $|g^{(1)}(0,\rho)|$ was represented by a regularized cubic B-spline, $|g^{(1)}(0,\rho_i)|_{\mathrm{fit}}=\sum_{j=1}^{M}B_{ij}C_j$, where $B_{ij}$ denotes the cubic B-spline basis matrix evaluated at the spatial points $\rho_i$ within the fitting region and $C_j$ are the $M=30$ spline coefficients. The coefficients were determined by fitting the experimentally measured fringe amplitude,

\begin{equation}
    A(E,\rho_i)
    =
    2\sqrt{I_0(E,\rho_i)I_S(E,\rho_i)}
    \,|g^{(1)}(0,\rho_i)|_{\mathrm{fit}},
\end{equation}

using a second-difference regularization of the spline coefficients to suppress noise-driven variations.

The uncertainty of the fitted coherence was estimated from the 
residuals between the directly normalized and fitted 
$|g^{(1)}(0,\rho)|$. The local standard deviation ($\sigma$) of these residuals 
was calculated within a moving spatial window and the resulting $\pm \sigma$ interval taken as the 
uncertainty envelope.

\section*{Supplementary Note 6: Scattering model}
\setcounter{subsection}{0}
\label{sec:model}

\begin{figure*}
    \centering
    \includegraphics[width=1\linewidth]{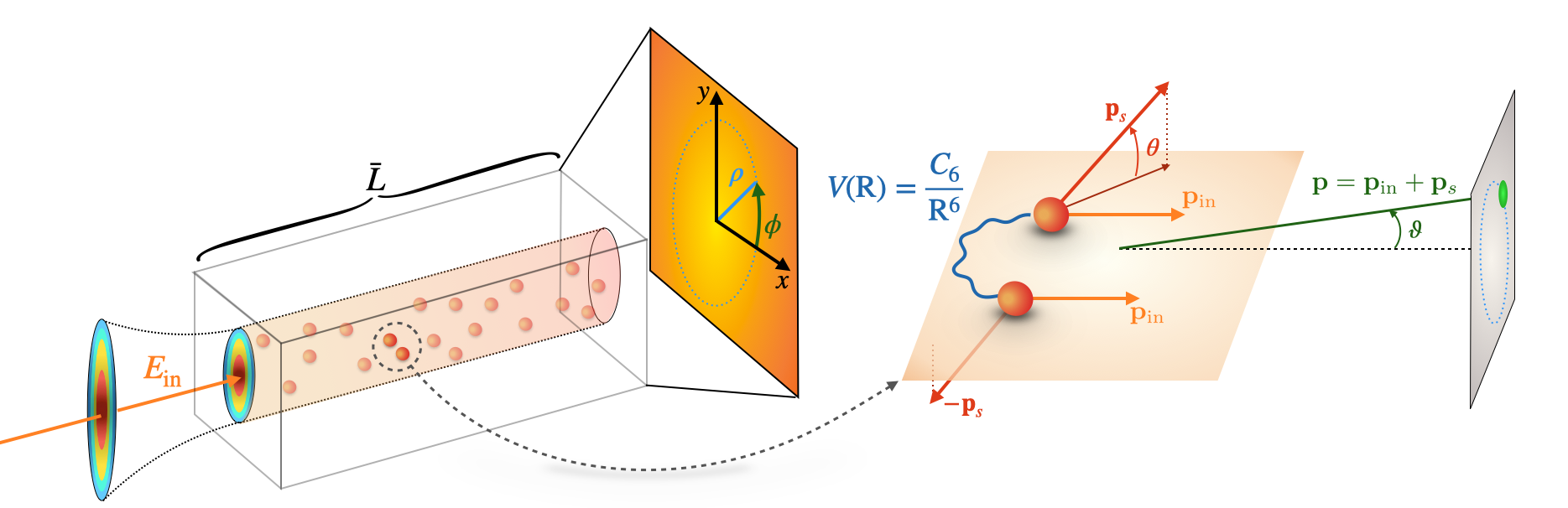}
    \caption{Schematic of the scattering model. Incident field $E_{\mathrm{in}}$ creates an exciton ensemble with initial momenta $\mathbf{p}_{\mathrm{in}}$. The magnified region shows two excitons separated by $\mathrm{R}$, acquiring opposite momenta $\pm\bv{p}_s$ due to van der Waals interactions. The resulting momentum determines the emission angle of light $\vartheta$ which maps onto the radial position $\rho$ at the crystal's exit face.}
    \label{fig:Cartoon_Process}
\end{figure*}

To describe the spatial distribution of the detected light following exciton-exciton interaction, we consider a semiclassical scattering model. As illustrated in Fig.~\ref{fig:Cartoon_Process}, we divide the underlying physical process into three stages. First, an infrared laser prepares an ensemble of excitons via a two-photon transition, whose initial momentum is determined by the absorbed photons. The excitons subsequently interact through their mutual van der Waals potential, resulting in momentum redistribution. Finally, the excitons undergo radiative recombination, emitting single photons whose propagation directions are determined by the exciton momenta at emission. The spatial intensity distribution of the detected light is the resulting effect of this entire process.

\subsection{Creation of the Excitons}
We consider that two-photon optical excitation prepares an ensemble of excitons with identical center-of-mass momenta $\bv{p}_{\mathrm{in}}=2\hbar k_{\mathrm{IR}}\hat{\bv{z}}$ in the lab frame, where $k_{\mathrm{IR}}$ is the wavevector of the incident infrared photons inside the crystal. The subsequent radiative recombination produces a single yellow photon with wavevector magnitude $k_Y$. Since the refractive index of the crystal depends on the optical frequency, the combined wavevector of the two infrared excitation photons differs from that of the emitted yellow photon. Consequently, the initially prepared excitons exhibit a momentum mismatch with the radiative light cone. To account for this, we introduce $p_0=\hbar k_Y$ and the momentum ratio
$b=2k_{\mathrm{IR}}/k_Y$, such that the initial exciton momentum is $\bv{p}_{\mathrm{in}}=bp_0\hat{\bv{z}}$. Using $2k_{\mathrm{IR}}=29.1\,\mu\mathrm{m}^{-1}$
and $k_Y=33.6\,\mu\mathrm{m}^{-1}$, we obtain
$b\simeq0.866$~\cite{farenbruch2026interaction}. The corresponding refractive indices are $n_{\mathrm{IR}}\simeq2.65$ and $n_Y\simeq3.05$. They are consistent with the high-frequency dielectric constant $\varepsilon_{\infty}=6.95$ measured by ellipsometry at room temperature~\cite{ito1998optical}, which gives $\sqrt{\varepsilon_{\infty}}\simeq2.64$, and with the index of 3 used near the yellow excitons in Ref.~\cite{orfanakis2022rydberg}. These values are not precisely known at cryogenic temperature. A change of $n_{\mathrm{IR}}$ by $\pm0.05$ changes $b$ by $\pm0.016$ and the calculated wing intensity by less than $20\%$ for $4S$ to $7S$ at $75~\mathrm{mW}$.
For a spatially homogeneous ensemble of uncorrelated excitons of density   
$\varrho$, the nearest-neighbor separation $R$ follows the Poisson distribution
$P(R)=4\pi\varrho R^2\exp\left(-\frac{4\pi}{3}\varrho R^3\right)$. 
We account for the suppression of closely spaced exciton pairs due to blockade through the pair-correlation function $g^{(2)}(R)=R^6/(R^6+R_b^6)$, where $R_b$ is the blockade radius. The resulting normalized separation distribution can thus be given as 
$P_{ee}(R)=P(R)g^{(2)}(R)/\mathcal{N}$ where $\mathcal{N}$ is the normalization constant.
\subsection{Exciton-Exciton Interaction and Momentum Transfer}
Following optical excitation, the excitons interact via the van der Waals potential, which can redistribute their individual momenta and induce spatial motion. To describe the interaction-induced momentum transfer, we approximate the force experienced by each exciton as arising predominantly from its nearest neighbor.   
The displacement due to exciton-exciton interactions can be calculated from the coupled Newton's equations of motion, $\dot{\mathbf{p}}_j = - \nabla_{\mathbf{R}_j}V(\mathrm{R})$ and $\dot{\mathbf{R}}_j = \mathbf{p}_j/m_X $ where $j = \{1,2\}$ and $V(\mathrm{R}) = C_6/\mathrm{R}^6$, where $\mathbf{R} = \mathbf{R}_1 - \mathbf{R}_2$ is the exciton separation.

To establish the validity of the frozen-exciton approximation, we first estimate the interaction-induced displacement of the excitons before radiative emission.  Averaging over the nearest-neighbor distribution $P_{ee}(R)$ and emission times, we find that the mean interaction-induced displacement $\langle d_{\mathrm{int}}\rangle$ remains smaller than the blockade radius $R_b$. In particular, at an excitation power of $75~\mathrm{mW}$, an exciton moves on average by about $0.3 R_b$ ($6S$) and $0.15 R_b$ ($7S$) due to mutual interactions. Given that the blockade radii are $R_b \simeq 114~\mathrm{nm}$ ($6S$) and $173~\mathrm{nm}$ ($7S$), these displacements constitute less than $0.05\%$ of the crystal length $\bar{L} =90~\mu\mathrm{m}$. This justifies neglecting the changes in the exciton positions when calculating the spatial distribution of emitted light, while retaining their interaction-induced momentum transfer dynamics.

In the excitons' co-moving frame, the two interacting excitons acquire equal and opposite momenta $\pm\bv{p}_s$, such that their total 
momenta in the lab frame are $\bv{p}_{1,2}=bp_0\hat{\bv{z}}\pm\bv{p}_s$. The magnitude of the transferred momentum follows from Newton's equation of motion and is given as $p_s(t) = m_X|\dot{\mathbf{R}}(t)|/2$, and its direction is characterized by the spherical angles $(\theta, \phi)$ [Fig.~\ref{fig:Cartoon_Process}].
The resulting momentum transfer dynamics depends on the details of the exciton interactions which are known to feature both repulsive and attractive potential energy surfaces \cite{walther2018interactions}. %
For the repulsive interaction, the excitons move apart, whereas the attractive interaction drives them towards the short-range, where the van der Waals interactions give way to short-range physics, such as Pauli blockade and Auger ionization.
To account phenomenologically for these short-range effects, we introduce a cutoff radius
$a_{\mathrm{cut}}$ well below the Rydberg blockade radius. We impose an
absorbing boundary condition at this cutoff, assuming that exciton pairs
reaching $a_{\mathrm{cut}}$ before radiative emission no longer contribute
to the emitted light. Alternatively, we consider a reflecting boundary condition, in which exciton pairs reaching $a_{\mathrm{cut}}$ undergo elastic reflection and remain available for subsequent radiative emission.

Irrespective of whether the interaction is attractive or repulsive, the momentum transferred between excitons evolves with time under their mutual interaction. Consequently, the momentum at the time of radiative emission depends on when the excitons emit, as determined by their finite lifetime $\tau_L$. We account for this by assuming that
emission times follow an exponential probability distribution $e^{-t/\tau_L}/\tau_L$. Averaging over the initial nearest-neighbor separations and emission times, the resulting distribution of the
dimensionless scattering momentum $\tilde{p}_s=p_s/p_0$ for the absorbing boundary condition is given by
\begin{equation}
    \tilde{g}(\tilde{p}_s) = \frac{1}{\mathcal{N}}\int_{a_{\mathrm{cut}}}^{\infty}dR\;P_{ee}(R)\int_0^{t_{a_{\mathrm{cut}}}(R)}dt \frac{e^{-t/\tau_L}}{\tau_L}\delta\left(\tilde{p}_s - \frac{p_s(t)}{p_0}\right)
    \label{eq:gtilde_final}
\end{equation}
where $t_{a_{\mathrm{cut}}}(R)$ is the time required for an exciton pair with initial separation $R$ to reach the short-range cutoff $a_{\mathrm{cut}}$, and $\mathcal{N}$ is the normalization factor accounting for trajectories that emit before being absorbed. For the reflecting boundary condition, the time integration extends from $0$ to $\infty$.  Similarly, for repulsive interactions, the excitons move apart and never reach the short-range cutoff, so the time integration also extends to $\infty$, with the momentum determined by the repulsive interaction.

\begin{figure}[ht]
\centering
\includegraphics[width=1\textwidth]{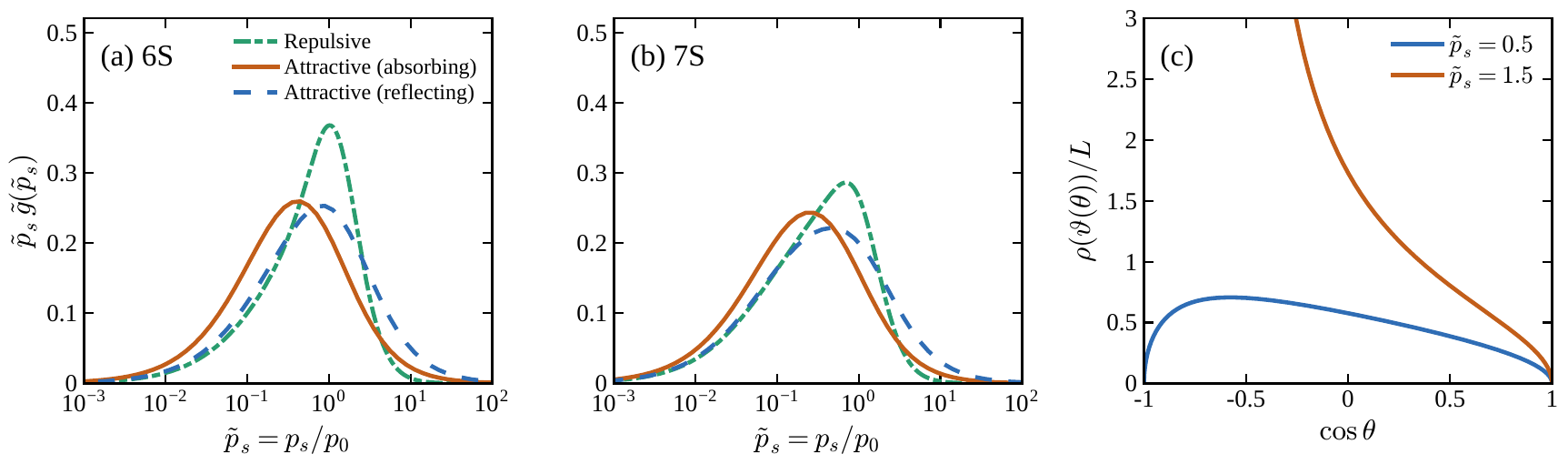}
\caption{Momentum-transfer distributions for the Rydberg exciton states (a) 6S and (b) 7S, comparing repulsive interactions with attractive interactions under absorbing and reflecting short-range boundary conditions, with $a_{\rm cut}=0.1R_b$. The parameters correspond to an excitation power of $75~\mathrm{mW}$ ($\alpha=0.33$, $\beta=0.84$, $\tilde\tau=0.27$ for 6S and $\alpha=0.25$, $\beta=0.95$, $\tilde\tau=0.21$ for 7S). (c) Transverse displacement $\rho/L$ as a function
of the scattering angle $\theta$ for different
dimensionless momentum transfers $\tilde p_s$.}
\label{fig:MomDist}
\end{figure}

Introducing the characteristic interexciton separation $R_c = (m_X|C_6|/p^2_0)^{1/6}$, timescale $t_c = \sqrt{m_XR^8_c/|C_6|}$, the relative scattering momentum distribution is determined by the dimensionless parameters $\alpha = R^3_c\varrho, \beta = R_b/R_c$ and $\tilde{\tau} = \tau_L/t_c$ which characterize exciton density, Rydberg blockade and available time for momentum transfer. The momentum distributions for repulsive interactions and
attractive interactions under absorbing and reflecting boundary conditions are shown in
Figs.~\ref{fig:MomDist}(a,b) for the 6S and 7S states, respectively. All three cases exhibit qualitatively similar momentum distributions, although their relative magnitudes differ depending on the interaction and short-range boundary condition. 
%
\subsection{Ray Emission Process}

Having established the momentum distribution of the interacting exciton ensemble, we now associate the direction of the emitted light with the final momentum of the exciton. Since the excitons are initially prepared with momentum $bp_0\hat{\bv{z}}$, their final momenta depend on both the initial optical excitation and the interaction-induced momentum transfer. As illustrated in Fig.~\ref{fig:Cartoon_Process}, a light ray is emitted at a polar angle $\vartheta$ in the lab frame and propagates over a longitudinal distance $L$ reaching the end of the crystal at a radial distance
\begin{align}
    \rho(\vartheta(\theta))=L\tan\vartheta(\theta)
    =L\frac{\tilde p_s\sin\theta}
    {b+\tilde p_s\cos\theta},
\end{align}
from the center of the beam. The mapping between the scattering angle $\theta$ and the detector position exhibits two distinct regimes depending on the relative scattering momentum strength. For $\tilde p_s<b$, the radial distance is bounded by $\rho_{\max}=L\tilde p_s/\sqrt{b^2-\tilde p_s^2}$. Within this range, each radial position $0<\rho<\rho_{\max}$ is reached by two distinct scattering angles $\theta_i$. This arises because the addition of the initial and transferred momenta makes the emission angle $\vartheta$ a non-monotonic function of $\theta$. For $\tilde p_s\geq b$, by contrast, the radial distance is unbounded, with each $\rho>0$ corresponding to a single forward-propagating trajectory, as illustrated in \frefp{fig:MomDist}{c}.

Assuming an isotropic distribution of the transferred momentum 
in the co-moving frame, $P_e(\theta,\phi)=\sin\theta/(4\pi)$, 
the probability distribution of the rays reaching the detector 
is given by
\begin{equation}
    P_d(\rho,\phi) =
    \int_{\mathrm{forward}} d\theta\,
    P_e(\theta,\phi)
    \delta\!\big(\rho-\rho(\vartheta(\theta))\big) =
    \frac{1}{4\pi L}
    \int_{\mathrm{forward}} dx\,
    \delta\!\big(\tilde\rho-f(x)\big),
    \label{single;prob}
\end{equation}
where $x=\cos\theta$, $\tilde\rho=\rho/L$, and 
$f(x)=\tilde p_s\sqrt{1-x^2}/(b+\tilde p_s x)$. The integration  is restricted to forward-propagating rays satisfying  $b+\tilde p_s x>0$. The two regimes exhibit distinct probability distributions at the detector.
For $\tilde p_s<b$, all scattering trajectories reach the detector, and the probability distribution has finite support, and consequently, the distribution is normalized to $2\pi\int_0^\infty P_d(\rho,\phi)\,d\rho=1$. For $\tilde p_s>b$, scattering trajectories with $x<-b/\tilde p_s$ do not reach the detector, and the remaining trajectories produce a distribution without a finite radial cutoff; the integrated probability therefore decreases with increasing $\tilde p_s$, approaching $1/2$ as $\tilde p_s\to\infty$, and hence does not establish a well defined probability distribution.
\begin{figure}[ht]
\centering
\includegraphics[width=1\textwidth]{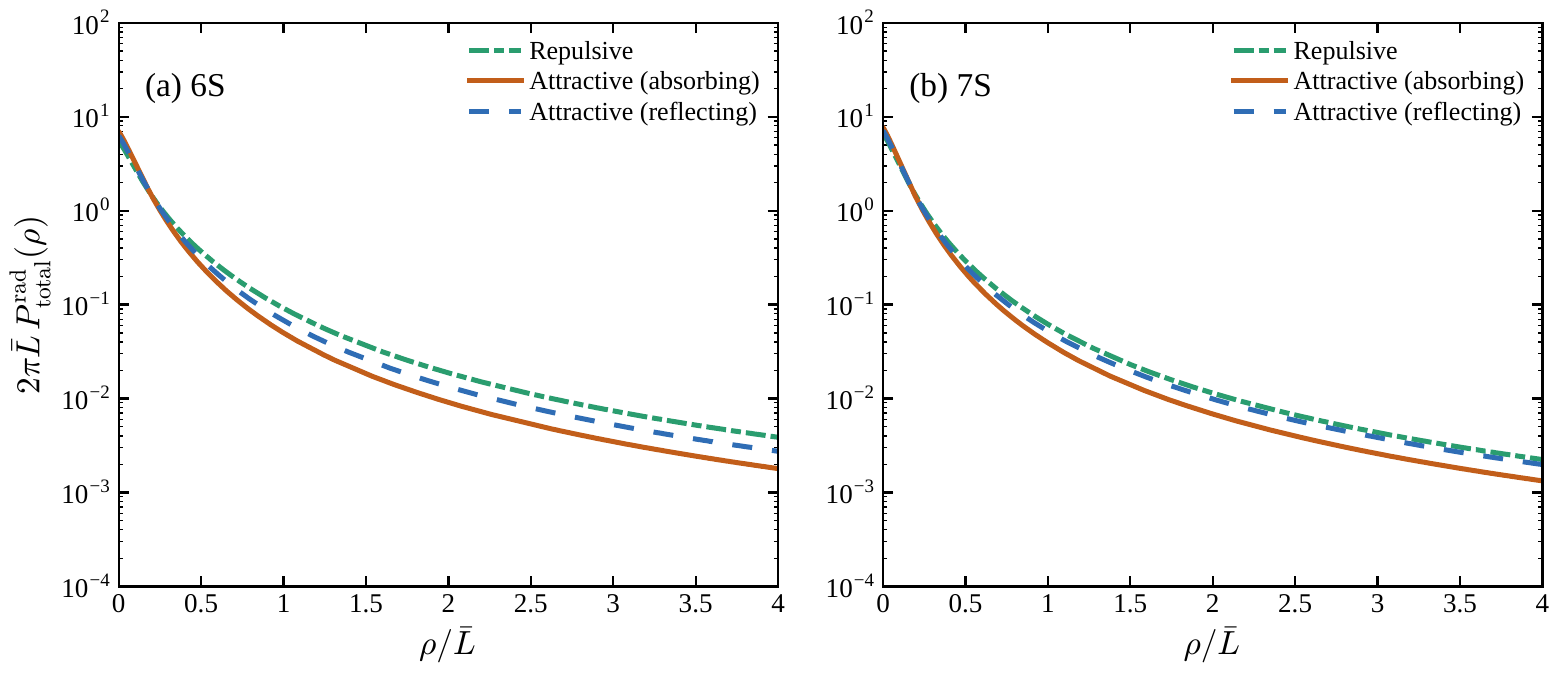}
\caption{Spatial probability distributions of light emitted onto the detector for the Rydberg exciton states (a) 6S and (b) 7S. The distributions account for the momentum mismatch between two-photon excitation and single-photon emission, including the radiative light-cone constraint, before photon absorption is included. The parameters are those of Fig.~\ref{fig:MomDist}. Results are shown for repulsive interactions and attractive interactions under absorbing and reflecting short-range boundary conditions, with $a_{\rm cut}=0.1R_b$.}
\label{fig:ProbDist}
\end{figure}

The above calculation characterizes the spatial distribution of the light emitted from a fixed emission distance $L$ and a fixed  magnitude of the transferred momentum. Within our spatially homogeneous frozen gas model, we thus assume a uniform emission probability along the crystal, such that the spatial distribution of the emitted light is obtained by integrating over both the emission positions and the transferred momenta given by \eref{eq:gtilde_final},
\begin{align}
    P_{\mathrm{total}}(\rho,\phi)
    =
    \frac{1}{\bar{L}}\int_0^\infty d\tilde p_s\,
    \widetilde g(\tilde p_s)\int_0^{\bar L}dL\,
    P_d(\rho,\phi,\tilde p_s;L).
    \label{eq:ProbDist}
\end{align}
The above description assumes that all scattered excitons can contribute to the emitted light. However, radiative recombination requires the final exciton momentum to match that of a yellow photon. The finite exciton linewidth allows a small momentum mismatch, defining a narrow radiative momentum shell around $p_0=\hbar k_Y$. We therefore retain only scattering trajectories satisfying
\begin{equation}
    p_0-\frac{\hbar\Delta k}{2}
    \leq |\bv{p}_{\mathrm{in}}+\bv{p}_s|
    \leq p_0+\frac{\hbar\Delta k}{2},
\end{equation}
where, in the lifetime-limited approximation, the width of the radiative momentum shell is given by $\Delta k(n,P)\simeq n_Y/[c\tau_L(n,P)]$, with $\tau_L(n,P)$ being the exciton lifetime obtained from independent time-resolved measurements~\cite{Chakrabarti2025}. The modified dimensionless detector-plane probability distribution $\widetilde P^{\mathrm{rad}}(y,\phi,\tilde p_s)$ is thus obtained by restricting the angular integration to radiatively allowed scattering trajectories for a given transferred momentum $\tilde p_s$, without modifying the underlying momentum distribution $\widetilde g(\tilde p_s)$.

Because of the momentum mismatch, an exciton can reach the radiative shell only if the transferred momentum exceeds $(1-b)p_0\simeq0.13p_0$. The shell therefore selects excitons that have received an appreciable kick, and filters out those that emit before a significant momentum transfer. Without this mismatch ($b=1$), the shell would instead favor the weakest kicks, which leave the emission close to the forward direction [Fig.~\ref{fig:Model_SI}(f)]. Unscattered excitons also lie outside this shell. They can still emit because momentum conservation is relaxed by the finite size of the crystal, as in phase-mismatched second-harmonic generation~\cite{farenbruch2026interaction}. We do not calculate their emission efficiency. The unscattered profile $I_0$ is instead matched to the measured central emission, and the weights $w_j$ of the main text only account for the scattering probabilities.
  
The resulting spatial distributions are shown in
\frefp{fig:ProbDist}{a,b} for the 6S and 7S states,
respectively. Repulsive interactions and attractive
interactions under different short-range boundary
conditions yield qualitatively similar spatial emission profiles, which differ by at most a factor of about two in the outer wings. They do not depend on the exact value of $a_{\mathrm{cut}}$, which we varied between $0.05R_b$ and $0.3R_b$. This suggests that the normalized spatial distribution of emitted light is relatively insensitive to the sign of the interaction potential and the treatment of short-range physics within our model. Moreover, the excitation bandwidth addresses several $nS$ and $nD$ states, so that $C_6$ should be understood as an effective interaction strength. In the following, we use the repulsive case, which does not require a short-range cutoff.

\subsection{Photon absorption}


Photons emitted at larger angles travel longer distances within the crystal and consequently experience stronger absorption. To account for this effect, we introduce an exponential attenuation factor,
\begin{equation}
    \mathcal{A}(y,\rho)=
    \exp\left(
    -\frac{L\sqrt{1+y^2}}{L_{\mathrm{abs}}}
    \right)
    =
    \exp\left(
    -\frac{\rho\sqrt{1+y^2}}{yL_{\mathrm{abs}}}
    \right),
    \label{eq:absorption_factor}
\end{equation}
where $y=\rho/L$ and $L_{\mathrm{abs}}$ is the absorption length of the emitted light. Based on transmission measurements using pulsed yellow excitation, we adopt an absorption length of $L_{\mathrm{abs}}\approx100~\mu\mathrm{m}$ in the model.

Including both the radiative constraint and absorption, the probability distribution averaged over the emission positions throughout the crystal becomes
\begin{equation}
    P_{\mathrm{crystal}}^{\mathrm{rad,abs}}
    (\rho,\phi,\tilde p_s)
    =
    \frac{1}{\bar L}
    \int_{\rho/\bar L}^{\infty}
    \frac{dy}{y}\,
    \widetilde P^{\mathrm{rad}}(y,\phi,\tilde p_s)
    \mathcal{A}(y,\rho),
    \label{eq:Pcrystal_rad_abs}
\end{equation}
where $\widetilde P^{\mathrm{rad}}$ is the dimensionless detector-plane probability distribution restricted to radiatively allowed scattering trajectories. The resulting spatial probability distribution is obtained by averaging over the momentum distribution,
\begin{equation}
    P_{\mathrm{total}}^{\mathrm{rad,abs}}(\rho,\phi)
    =
    \int d\tilde p_s\,
    \widetilde g(\tilde p_s)
    P_{\mathrm{crystal}}^{\mathrm{rad,abs}}
    (\rho,\phi,\tilde p_s).
    \label{eq:Ptotal_rad_abs}
\end{equation}
The individual effects of the radiative momentum constraint and photon absorption on the calculated spatial intensity profiles are illustrated in Figs.~\ref{fig:Model_SI}(a--c) and discussed below.

\subsection{Calculation of spatial intensity profiles}
To evaluate the spatial distributions derived above for different Rydberg states and excitation powers, we first determine the relevant interaction parameters and exciton densities.

The exciton density is evaluated by adapting the approach of references~\cite{farenbruch2026interaction,Schweiner2017even}. Accounting for our excitation spot size, local crystal quality, and pulsed excitation conditions, the exciton density in the absence of blockade is estimated as
\begin{equation}
    \varrho_0(n,P)=
    \frac{30\,P_{\mathrm{mW}}^2}{(n^\ast)^{3.25}}
    \;\si{\micro\meter}^{-3},
\end{equation}
where $P_{\mathrm{mW}}$ is the average incident infrared power expressed in mW, and $n^\ast=n-\delta_S$ is the effective principal quantum number, with 
$\delta_S=0.56$~\cite{rogers2022high}.

\begin{figure*}[htbp]
    \centering
    \includegraphics[width=\textwidth]{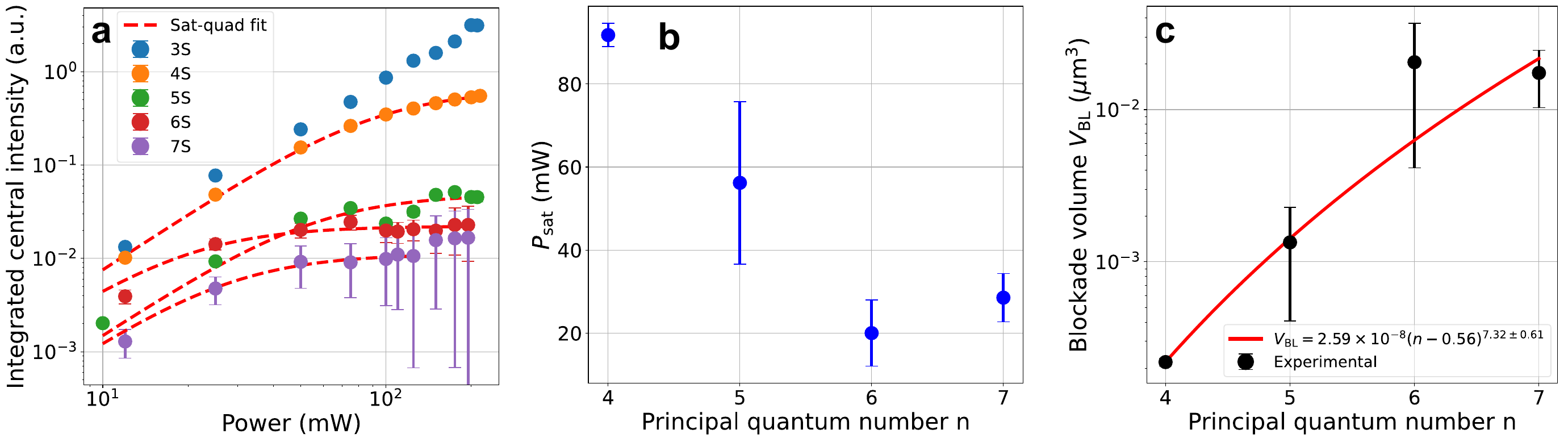}
    \caption{\textbf{Experimental determination of the 
    effective Rydberg blockade volume.}
    \textbf{a}, Integrated central emission intensity as a function of the average incident infrared power for the $3S$ to $7S$ Rydberg states. The red dashed curves represent fits to the saturating quadratic function described by \eref{eq:sat_quad_I}. The $3S$ state is excluded from the fitting analysis owing to its weak saturation within the investigated power range. The observed power-dependent saturation behaviour is similar to that reported in Ref.~\cite{farenbruch2026interaction}.
    \textbf{b}, Extracted characteristic saturation powers $P_{\mathrm{sat}}$ as a function of the principal quantum number $n$. Error bars represent the fitting uncertainties.
    \textbf{c}, Effective blockade volumes calculated from the extracted saturation powers, with error bars obtained by propagating the corresponding uncertainties. The solid red curve represents a weighted power-law fit of the form 
    $V_{\mathrm{BL}}=V_0(n^\ast)^\gamma$, yielding 
    $V_0=2.59\times10^{-8}~\si{\micro\meter}^{3}$ and $\gamma=7.32$.}
    \label{fig:Blockade_volume}
\end{figure*}

The effective blockade volume is inferred from the saturation of the integrated central emission intensity of different Rydberg states as a function of excitation power [Fig.~\ref{fig:Blockade_volume}(a)]. The intensity is fitted by a saturating quadratic function,
\begin{equation}
    I(n,P)=
    \frac{A(n)P^2}{1+\left(P/P_{\mathrm{sat}}(n)\right)^2},
    \label{eq:sat_quad_I}
\end{equation}
where $A(n)$ is the state-dependent amplitude coefficient and $P_{\mathrm{sat}}(n)$ is the characteristic saturation power. For a given Rydberg state, the integrated emission intensity is assumed to be proportional to the exciton density, since each 
radiatively recombining exciton contributes a single photon to the emission. The exciton density, accounting for saturation due to Rydberg blockade, is expressed as
\begin{equation}
    \varrho(n,P)=
    \frac{\varrho_0(n,P)}
    {1+\varrho_0(n,P)V_{\mathrm{BL}}(n)}.
\end{equation}
Substituting the expression for the unblocked exciton density $\varrho_0(n,P)$ and comparing the denominators of the intensity and density expressions yields
\begin{equation}
    \frac{1}{P_{\mathrm{sat,mW}}^2(n)}
    =
    \frac{30}{(n^\ast)^{3.25}}
    \frac{V_{\mathrm{BL}}(n)}{\si{\micro\meter}^{3}}.
\end{equation}
The effective blockade volume is thus obtained as
\begin{equation}
    V_{\mathrm{BL}}(n)=
    \frac{(n^\ast)^{3.25}}
    {30\,P_{\mathrm{sat,mW}}^2(n)}
    \;\si{\micro\meter}^{3}.
\end{equation}
A power-law fit to the experimentally extracted blockade volumes as a function of the effective principal quantum number [Fig.~\ref{fig:Blockade_volume}(c)] yields
\begin{equation}
    V_{\mathrm{BL}}(n)=
    2.59\times10^{-8}(n^\ast)^{7.32}
    \;\si{\micro\meter}^{3}.
\end{equation}
The extracted scaling is close to the expected $(n^\ast)^7$ dependence of the Rydberg blockade volume~\cite{kazimierczuk2014giant,assmann2020semiconductor}. For the $6S$ state, the corresponding effective blockade diameter $2(3V_{\mathrm{BL}}/4\pi)^{1/3}\simeq229~\mathrm{nm}$ is comparable to the emission wavelength inside the crystal, $\lambda_0/n_Y\simeq187~\mathrm{nm}$.

The van der Waals interaction coefficients $C_6(n)$ are obtained from the scaling law of Ref.~\cite{walther2018interactions} for $nS$--$nS$ pairs, extrapolated to the low $n$ considered here. Using these coefficients and the exciton densities calculated above, the dimensionless parameter $\alpha=R_c^3\varrho$ is evaluated for each principal quantum number and excitation power, while $\beta=R_b/R_c$ is evaluated for each principal quantum number using the effective blockade radius $R_b=(3V_{\mathrm{BL}}/4\pi)^{1/3}$. The dimensionless time $\tilde\tau=\tau_L/t_c$ is calculated with the exciton mass $m_X=1.57\,m_e$~\cite{assmann2020semiconductor} and with the measured low-power lifetimes of $3.1$, $5.1$, $11.4$, $19$ and $20~\mathrm{ps}$ for $3S$ to $7S$~\cite{Chakrabarti2025}. These lifetimes are multiplied by $e^{-P/300~\mathrm{mW}}$ to account for their measured decrease by up to $50\%$ at $200~\mathrm{mW}$~\cite{Chakrabarti2025}.

Assuming that the local emission intensity reflects the probability of photon detection at a given lateral distance, the normalized spatial probability distribution is used to represent the intensity profile $I_{\mathrm{XX}}(\rho)$. Since scattered and unscattered excitons originate from the same region, the scattered profiles are convolved with the Gaussian profile $I_0$ of the central emission, which has a standard deviation of $5.2~\mu\mathrm{m}$ [Fig.~2(a) of the main text].

The complete spatial intensity profile is obtained by combining the Rydberg--Rydberg scattering contribution with the unscattered central Gaussian component and the fixed-defect scattering contribution, as described in the main text and its Methods section~\cite{tiwari2026low}. Similar to the Rydberg--Rydberg scattering contribution, the fixed-defect scattering profile is averaged over the emission positions throughout the crystal, accounting for absorption along the actual photon propagation path. 
Owing to the low defect density, this contribution remains considerably weaker than that of Rydberg--Rydberg scattering at sufficiently high exciton densities. Each component is independently normalized to unit integral and combined according to Eq.~(2) of the main text, reproduced below.
\begin{equation}
    I(\rho)=w_0 I_0(\rho)
    +w_{\mathrm{def}}I_{\mathrm{def}}(\rho)
    +w_{\mathrm{XX}}I_{\mathrm{XX}}(\rho).
\end{equation}

\begin{figure*}[htbp]
    \centering
    \includegraphics[width=0.5\textwidth]{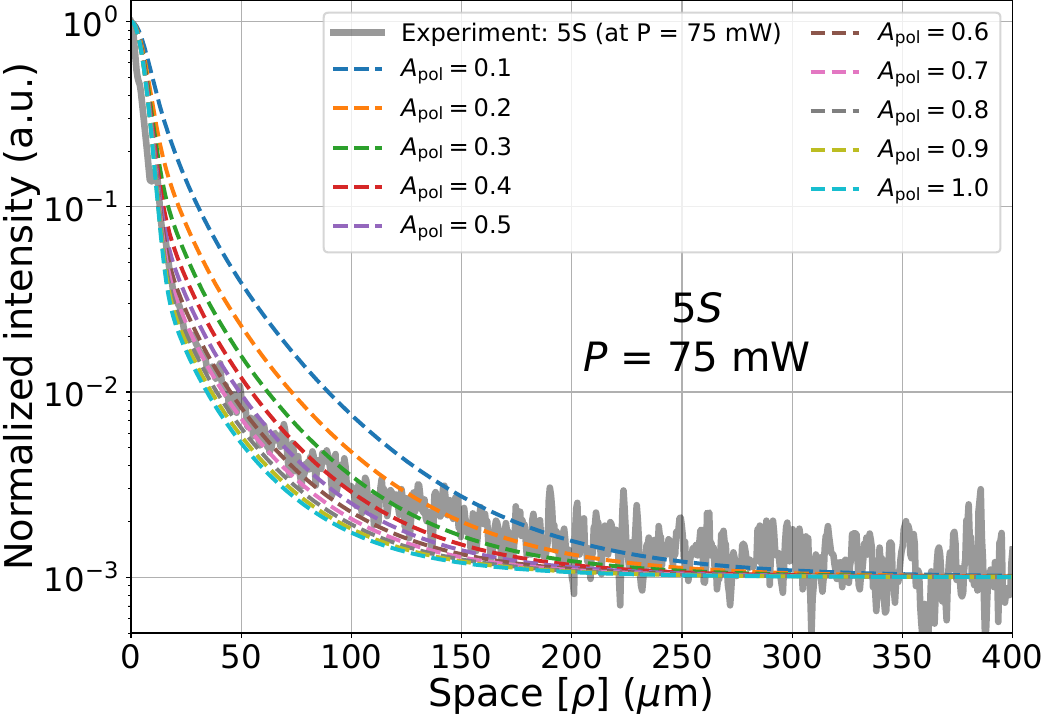}
    \caption{\textbf{Sensitivity of the scattering model to the polarization loss parameter.}
    Sensitivity of the calculated spatial intensity 
    profile to $A_{\mathrm{pol}}$ for the $5S$ state at 
    $75~\mathrm{mW}$, where $A_{\mathrm{pol}}=0.5$ is the value adopted in the main text.
    }
    \label{fig:Model_Apol}
\end{figure*}

As discussed in the main text, the Rydberg--Rydberg scattering rate is estimated from the measured depolarization rate as $\Gamma_{\mathrm{XX}}(n,P)=R_n(P)/A_{\mathrm{pol}}$, with $A_{\mathrm{pol}}=1$ corresponding to the assumption of complete polarization randomization per scattering event.
Figure~\ref{fig:Model_Apol} examines the sensitivity of the model to this assumption by varying $A_{\mathrm{pol}}$ from $0.1$ to $1$ for the $5S$ state at $75~\mathrm{mW}$, while keeping all other model parameters fixed.
The best agreement with this experimental profile is obtained for $A_{\mathrm{pol}}\simeq0.4$--$0.6$, whereas $A_{\mathrm{pol}}=1$ underestimates the wing intensity by less than a factor of two up to $\rho\simeq60~\mu\mathrm{m}$ and $A_{\mathrm{pol}}\lesssim0.2$ clearly overestimates it. We therefore adopt $A_{\mathrm{pol}}=0.5$ for all states and powers. To test this choice, we compare the model with the 12 other profiles ($4S$ to $7S$ at $50$, $75$ and $150~\mathrm{mW}$, and $5S$ at $25~\mathrm{mW}$), which are not used to set $A_{\mathrm{pol}}$. The average root-mean-square deviation of $\log_{10}I$ between $10$ and $300~\mu\mathrm{m}$ decreases from $0.25$ for $A_{\mathrm{pol}}=1$ to $0.21$ for $A_{\mathrm{pol}}=0.5$. This value is an effective parameter and not a microscopic determination of the polarization loss.

For excitation powers at which experimental values are unavailable (see Fig.~4(e) in the main text), the rates are obtained by interpolation or extrapolation of the available data. For the $3S$ state, the rates are estimated by extrapolating the principal-quantum-number dependence of the measured rates.

\begin{figure*}[htbp]
    \centering
    \includegraphics[width=\textwidth]{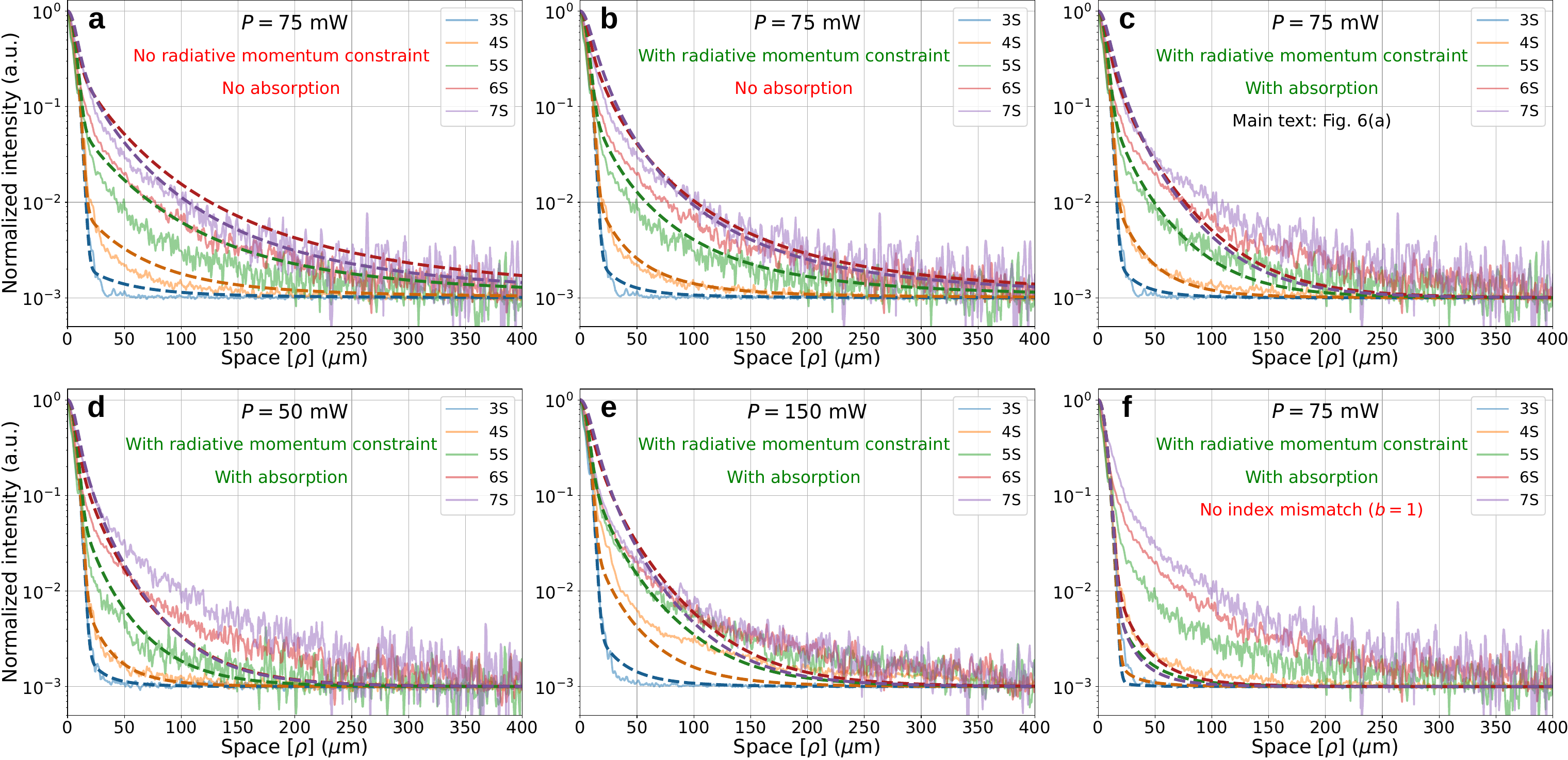}
    \caption{\textbf{Influence of the radiative momentum constraint and photon absorption on the calculated spatial emission profiles.}
    Normalized spatial intensity profiles for Rydberg states ranging from $3S$ to $7S$ at an average incident infrared power of $75~\mathrm{mW}$, calculated \textbf{a}, without the radiative momentum constraint and absorption, \textbf{b}, with the radiative momentum constraint but without absorption, and \textbf{c}, incorporating both the radiative momentum constraint and absorption during photon propagation, corresponding to 
    Fig.~6(a) of the main text. Interestingly, the model without absorption provides better agreement with the experimental profiles, suggesting that the absorption coefficient adopted in the model may be overestimated.
    \textbf{d,e}, Comparison between experimental and calculated spatial intensity profiles at average incident infrared powers of $50~\mathrm{mW}$ and $150~\mathrm{mW}$, respectively, incorporating both the radiative momentum constraint and photon absorption. \textbf{f}, Same as \textbf{c}, without the index mismatch between excitation and emission ($b=1$). In all panels, solid curves represent the experimental data, while dashed curves represent the 
    predictions of the scattering model, with $A_{\mathrm{pol}}=0.5$.}
    \label{fig:Model_SI}
\end{figure*}

Figures~\ref{fig:Model_SI}(a--c) illustrate the individual effects of the radiative momentum constraint and photon absorption on the calculated spatial intensity profiles for Rydberg states ranging from $3S$ to $7S$ at an excitation power of $75~\mathrm{mW}$. While Fig.~\ref{fig:Model_SI}(a) considers neither of these effects, Fig.~\ref{fig:Model_SI}(b) incorporates only the radiative momentum constraint, and Fig.~\ref{fig:Model_SI}(c) includes both effects, corresponding to Fig.~6(a) of the main text. Interestingly, 
neglecting photon absorption provides better agreement with the experimental profiles, suggesting that the effective absorption coefficient adopted in the present model may be overestimated. Figure~\ref{fig:Model_SI}(f) shows the same calculation as Fig.~\ref{fig:Model_SI}(c), but without the index mismatch between excitation and emission ($b=1$). The calculated wings are then reduced by more than one order of magnitude for $n\geq4$, which shows that the mismatch is essential once the radiative constraint is included.

Figures~\ref{fig:Model_SI}(d,e) extend the comparison between the experimental data and the complete scattering model to excitation powers of $50~\mathrm{mW}$ and $150~\mathrm{mW}$, respectively. The model reproduces the experimental profiles well for lower principal quantum numbers and up to moderate excitation powers. Deviations become more pronounced with increasing principal quantum 
number, even at low excitation powers, and mostly correspond to an underestimation of the outer wings beyond about $100~\mu\mathrm{m}$. Closer to the center, the model overestimates the $6S$ wings by up to a factor of about two. At $150~\mathrm{mW}$, they become comparable for all states with $n\geq4$.

\clearpage
\section*{Supplementary Note 7: Optical outcoupling constraint and the possible role of surface roughness}
\setcounter{subsection}{0}
\label{sec:outcoupling}

\begin{figure*}[htbp]
    \centering
    \includegraphics[width=0.92\textwidth]{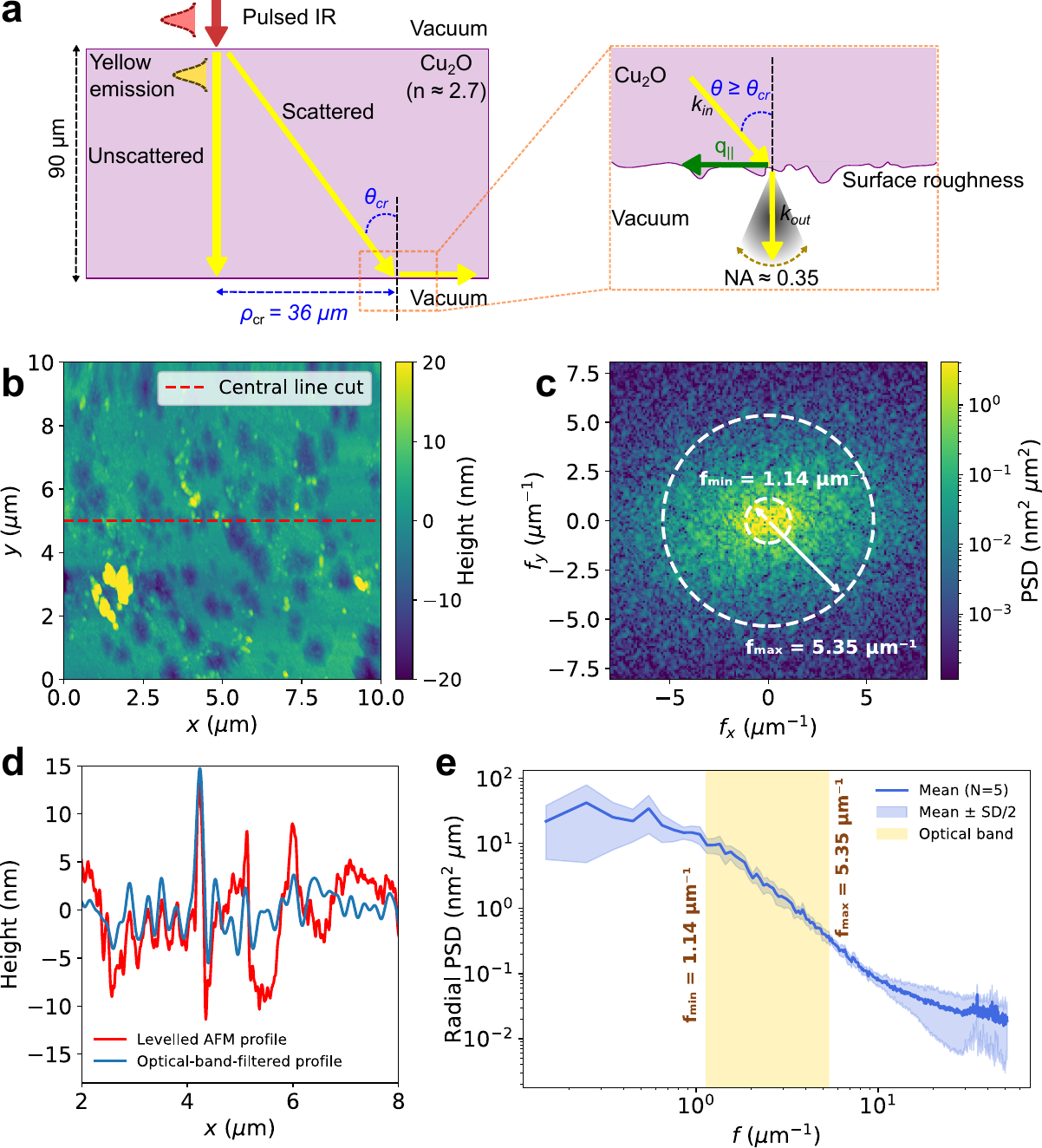}
    \caption{\textbf{Optical outcoupling constraint and surface roughness analysis.}
    \textbf{a}, Schematic of the total internal reflection constraint and the proposed surface-roughness-assisted outcoupling mechanism (inset).
    \textbf{b}, Representative AFM topography of the polished Cu$_2$O surface.
    \textbf{c}, Corresponding two-dimensional power spectral density (PSD), with the optical spatial-frequency band enclosed by the two dashed circles.
    \textbf{d}, Levelled and optical-band-filtered height profiles along the central line indicated in \textbf{b}. 
    \textbf{e}, Mean radial PSD obtained from five independent AFM scans. The blue shaded region represents the mean $\pm$ half the standard deviation, and the yellow shaded region indicates the optical band.
    }
    \label{fig:S_out}
\end{figure*}

For an ideally flat Cu$_2$O--vacuum interface, conservation of the in-plane photon momentum imposes a constraint on the outcoupling of photons propagating within the crystal. As illustrated in Fig.~\ref{fig:S_out}\textbf{a}, photons incident on the exit surface at angles exceeding the critical angle
\begin{equation}
    \theta_{\mathrm{cr}} =
    \sin^{-1}\left(\frac{1}{n}\right)
    \simeq 21.7^\circ,
\end{equation}
where we take the commonly used value $n\simeq 2.7$ for the refractive index of Cu$_2$O~\cite{makhonin2024nonlinear}, undergo total internal reflection. For a propagation distance of $L=90~\mu\mathrm{m}$, this corresponds to a maximum lateral displacement of
\begin{equation}
    \rho_{\mathrm{cr}} =
    L\tan\theta_{\mathrm{cr}}
    \simeq 36~\mu\mathrm{m}.
\end{equation}
The observation of spatial wings extending well beyond this distance therefore suggests the presence of an additional momentum-relaxing outcoupling mechanism at the exit surface. Using the larger index $n_Y\simeq3.05$ of Supplementary Note~6 gives $\theta_{\mathrm{cr}}\simeq19.1^\circ$ and $\rho_{\mathrm{cr}}\simeq31~\mu\mathrm{m}$, and only extends the upper limit of the optical band defined below from $5.35$ to $6.0~\mu\mathrm{m}^{-1}$, which does not change this conclusion.

One possible mechanism is microscopic surface roughness, which locally breaks the translational symmetry of the interface and can provide the additional in-plane momentum required for outcoupling, as illustrated in the inset of Fig.~\ref{fig:S_out}\textbf{a}. Such surface scattering may redirect a fraction of the incident light towards the collection optics while preserving information about its position of arrival at the exit surface.

The in-plane momentum transfer $\mathbf{q}_{\parallel}$ required for this process satisfies
\begin{equation}
    \mathbf{k}_{\mathrm{out},\parallel}
    =
    \mathbf{k}_{\mathrm{in},\parallel}
    + \mathbf{q}_{\parallel}.
\end{equation}
For photons incident beyond the critical angle, the magnitude of the in-plane wavevector lies within the interval
\begin{equation}
    k_0 \leq k_{\mathrm{in},\parallel} \leq nk_0,
\end{equation}
where $k_0=2\pi/\lambda_0$ is the vacuum wavevector. For strictly normal outcoupling, $k_{\mathrm{out},\parallel}=0$, the required magnitude of the
surface momentum transfer therefore satisfies
\begin{equation}
    k_0 \leq q_{\parallel} \leq nk_0.
\end{equation}
Accounting for the finite numerical aperture (NA) of the collection optics, the accessible outgoing in-plane wavevector extends up to $k_0\mathrm{NA}$, broadening the interval of relevant surface momentum transfers to
\begin{equation}
    k_0(1-\mathrm{NA})
    \leq q_{\parallel}
    \leq k_0(n+\mathrm{NA}).
\end{equation}
Expressing the momentum transfer in terms of the surface spatial frequency $f=q_{\parallel}/(2\pi)$, we define the optical spatial-frequency band as
\begin{equation}
    \boxed{
    \frac{1-\mathrm{NA}}{\lambda_0}
    \leq f \leq
    \frac{n+\mathrm{NA}}{\lambda_0}
    }.
\end{equation}
For a representative yellow emission wavelength of $\lambda_0=570~\mathrm{nm}$ and a collection numerical aperture of $\mathrm{NA}\simeq 0.35$, this yields $f_{\min}=1.14~\mu\mathrm{m}^{-1}$ and $f_{\max}=5.35~\mu\mathrm{m}^{-1}$.

To investigate the presence of surface roughness components within this spatial-frequency band, we performed atomic force microscopy (AFM) measurements in tapping mode (Nano-Observer, CSI) on the polished Cu$_2$O exit surface. The measurements were carried out inside a glovebox to minimize additional surface contamination. The topography was acquired over $10\times10~\mu\mathrm{m}^2$ regions with $1024\times1024$ pixels, corresponding to a lateral sampling interval of approximately $9.8~\mathrm{nm}$, with subnanometre vertical resolution. A representative topography after plane subtraction and line-by-line levelling is shown in Fig.~\ref{fig:S_out}\textbf{b}. 

The corresponding two-dimensional power spectral density (PSD), calculated after applying a Hann window to the levelled topography, is shown in Fig.~\ref{fig:S_out}\textbf{c}. The two dashed circles of radii $f_{\min}$ and $f_{\max}$ enclose the spatial-frequency components relevant to the proposed
outcoupling mechanism. To visualize the contribution of these components in real space, we reconstruct the surface topography by retaining only the Fourier
components within this annular region. Figure~\ref{fig:S_out}\textbf{d} compares the original levelled height profile with the corresponding optical-band-filtered profile along the central line cut indicated in Fig.~\ref{fig:S_out}\textbf{b}.

To assess the statistical significance of these surface features, five AFM scans were acquired within the region of the crystal used for the optical measurements.
The mean radially integrated PSD is shown in Fig.~\ref{fig:S_out}\textbf{e}, with the blue shaded region representing the mean $\pm$ half the standard deviation across the five scans. The yellow shaded region highlights the optical spatial-frequency band.

The relative contribution of this band to the surface-height variance is quantified by
\begin{equation}
    \eta_{\mathrm{var}} =
    \frac{
        \displaystyle\int_{f_{\min}}^{f_{\max}}
        \overline{S}(f)\,\mathrm{d}f
    }{
        \displaystyle\int_{\mathrm{measured\ range}}
        \overline{S}(f)\,\mathrm{d}f
    },
\end{equation}
where $\overline{S}(f)$ is the mean radially integrated PSD. We obtain a variance fraction of $(29.92\pm5.93)\%$, with the uncertainty estimated from half the standard deviation of the individual variance fractions.

The measured surface roughness thus contains spatial frequencies compatible with momentum-relaxing optical outcoupling. While the corresponding variance fraction does not directly quantify the outcoupling efficiency, it supports the plausibility of this mechanism. Resonant polariton effects and spatial dispersion may also modify optical propagation near the exciton resonance~\cite{ivchenko1981polariton}.

\section*{Supplementary Note 8: Crystal thickness measurement}
\label{sec:thickness}

\begin{figure*}[htbp]
    \centering
    \includegraphics[width=1\textwidth]{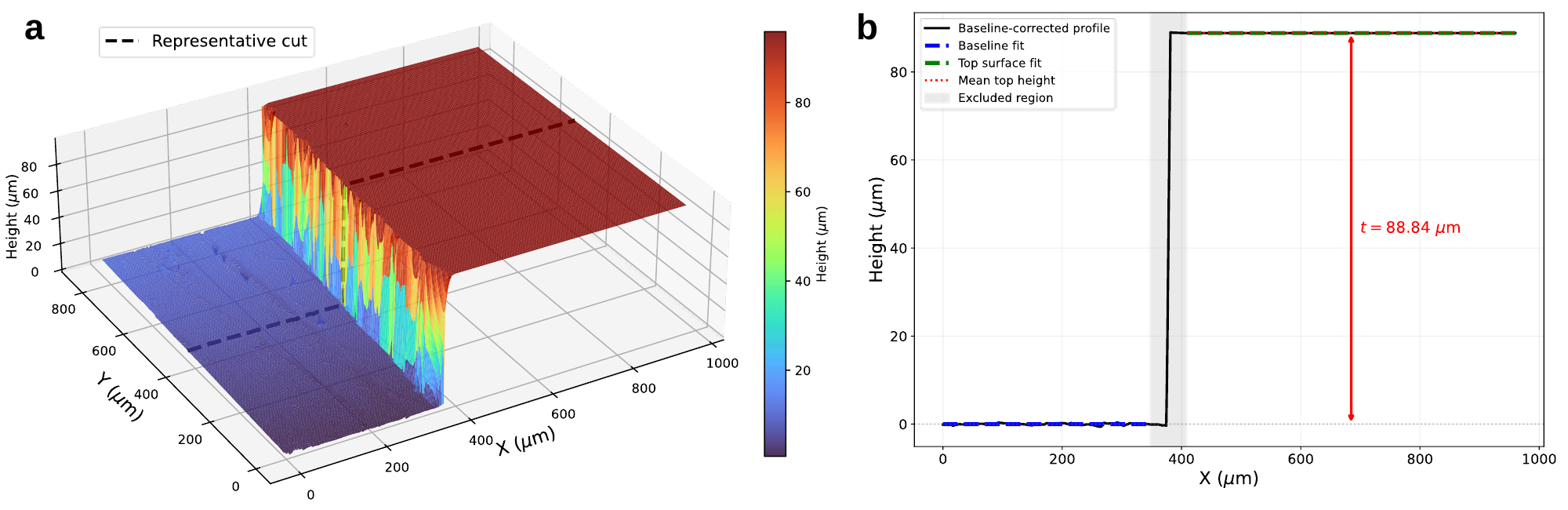}
    \caption{\textbf{Profilometric measurement of the Cu$_2$O crystal thickness.}
    \textbf{a}, Three-dimensional surface topography across the crystal edge, with the black dashed line indicating a representative line cut.
    \textbf{b}, Corresponding baseline-corrected height profile, showing the linear fits to the substrate and crystal surfaces. The grey shaded region indicates the excluded transition region, and the red arrow
    indicates the extracted thickness.}
    \label{fig:S_thickness}
\end{figure*}

The thickness of the Cu$_2$O crystal was determined by optical profilometry (Profilm3D, Filmetrics) across the crystal edge, as shown in Fig.~\ref{fig:S_thickness}\textbf{a}. For each horizontal line cut, the substrate and crystal surfaces were independently fitted with linear functions, excluding a region
of $\pm30~\mu\mathrm{m}$ around the crystal edge. The thickness was extracted from the mean height of the fitted crystal surface after baseline subtraction, as illustrated in
Fig.~\ref{fig:S_thickness}\textbf{b}. Statistical analysis over all valid horizontal line cuts yields a crystal thickness of $\bar{L}=(89.1\pm2.9)~\mu\mathrm{m}$,
where the uncertainty represents the standard deviation of the individual thickness measurements.

\clearpage
\bibliographystyle{apsrev4-2}
\bibliography{references}